\documentclass[11pt,a4paper]{article}

\usepackage[T1]{fontenc}
\usepackage[utf8]{inputenc}
\usepackage{lmodern,microtype}
\usepackage{amsmath,amssymb,amsthm,mathtools}
\usepackage[a4paper,left=29mm,right=29mm,top=28mm,bottom=27mm,
            headheight=14pt,headsep=8mm]{geometry}
\usepackage{xcolor,fancyhdr}
\definecolor{inklink}{HTML}{1D5163}
\usepackage[colorlinks=true,linkcolor=inklink,citecolor=inklink,
            urlcolor=inklink,bookmarksnumbered=true]{hyperref}
\hypersetup{pdftitle={Learning from Modular Bits with an Application to Post-Quantum Encryption},
            pdfauthor={Rustem Takhanov}}

\newtheorem{theorem}{Theorem}[section]
\newtheorem{lemma}[theorem]{Lemma}
\newtheorem{proposition}[theorem]{Proposition}
\newtheorem*{approximationtheorem}{Theorem}

\usepackage{tikz}
\usetikzlibrary{arrows.meta,positioning,calc,decorations.pathreplacing,
                backgrounds,fit}

\definecolor{pkeRecv}{HTML}{1D5163}
\definecolor{pkeSend}{HTML}{A85B1F}
\definecolor{pkePub}{HTML}{55606B}
\definecolor{pkeOdd}{HTML}{C9DDE3}

\newcommand{\pkesample}{\mathrel{\overset{\scriptscriptstyle\$}{\leftarrow}}}

\tikzset{
  pke/.style={font=\small, >={Stealth[length=2.2mm,width=1.8mm]},
              line cap=round, line join=round},
  pke box/.style={draw=#1, line width=.7pt, fill=#1!5, rounded corners=4pt,
                  inner xsep=7pt, inner ysep=6pt, align=left,
                  text width=5.65cm, anchor=north},
  pke tab/.style={fill=#1, text=white, rounded corners=2pt, inner xsep=5pt,
                  inner ysep=2.2pt, font=\footnotesize\bfseries,
                  anchor=west},
  pke lane/.style={font=\small\scshape, text=#1},
  pke msg/.style={->, line width=.9pt, draw=pkePub},
  pke msglabel/.style={fill=white, inner sep=2pt, text=pkePub,
                       font=\small},
  pke secret/.style={dash pattern=on 2pt off 2pt, line width=.7pt,
                     draw=pkeRecv!70},
  pke panel/.style={font=\footnotesize\bfseries, text=black!70, anchor=west},
  pke axis/.style={line width=.7pt, draw=black!75},
  pke tick/.style={line width=.6pt, draw=black!75},
  pke seg/.style={draw=white, line width=.5pt, fill=#1},
  pke brace/.style={decorate, decoration={brace, amplitude=4pt, raise=1pt},
                    line width=.6pt, draw=black!60},
  pke mbrace/.style={decorate, decoration={brace, mirror, amplitude=4pt,
                     raise=1pt}, line width=.6pt, draw=black!60},
  pke note/.style={font=\footnotesize, text=black!90, align=center},
}

\title{\vspace{-2em}\bfseries Learning from Modular Bits with \\ an Application to Post-Quantum Encryption}
\author{Rustem Takhanov}
\date{ }

\begin{document}
\maketitle

\begin{abstract}
A single observation of $cx\bmod p$ at a known nonzero input $x$ reveals the
multiplier $c$ by division in the prime field $\mathbb F_p$. Suppose we
observe products at many inputs, but each observation reveals only one bit, always in the same prescribed position. Can we find a multiplier
consistent with all the observed bits? The problem deciding whether such a multiplier exists is called \emph{Learning from Modular Bits} problem.
For every efficiently chosen bit
position $i$, we prove that $\mathsf{Learning}$-$\mathsf{from}$-$\mathsf{Modular}$-$\mathsf{Bits}_i$ is
$\mathsf{NP}$-hard in the worst case under randomized polynomial-time
reductions. A randomized polynomial-time algorithm that recovers a consistent
multiplier with a nonnegligible probability on every realizable list would imply
$\mathsf{NP}=\mathsf{RP}$. We reduce a constant-gap promise version of
directed simultaneous Diophantine approximation ($\mathsf{DSDA}$) to
$\mathsf{Learning}$-$\mathsf{from}$-$\mathsf{Modular}$-$\mathsf{Bits}_i$. 

We also construct a public-key encryption scheme whose public labels are
the least significant bits of modular products with a private multiplier $c$.
Recovering $c$ with nonnegligible probability, or predicting the message bit
in a fresh ciphertext with nonnegligible advantage, would suffice to solve
the worst-case gap shortest vector problem $\mathsf{GapSVP}_\gamma$.
The reductions are classical and use the decision version of scalar learning
with errors. For every sufficiently large $n$-bit public prime, the lattice
dimension is
$\ell=\lfloor\sqrt{n-1}\rfloor$ and the approximation factor is
$\gamma(\ell)=\widetilde O(\ell^{11/2})$.
\end{abstract}

\section{Introduction}

Post-quantum public-key cryptography has become a priority for both research
and deployment. On
2 December 2026, U.S. cybersecurity agencies reported that frontier AI
laboratories had disclosed findings affecting some cryptographic systems
already in use~\cite{pqcdisclosures}. Anthropic, OpenAI and other companies
endorsed the call to accelerate migration to post-quantum
standards~\cite{pqcjoint}, and Google has set 2029 as its own
target~\cite{pqcgoogle}. NIST's standardized key-encapsulation mechanism
ML-KEM is based on module learning with errors (Module-LWE)~\cite{mlkem}. In separate work, Anthropic~\cite{anthropicmodule} gave a quantum algorithm
that exploits the module structure over the ring
$(\mathbb{Z}/q\mathbb{Z})[X]/(X^n+1)$, where $n$ is a power of two.
For certain families of Module-LWE instances with fixed module rank,
short secrets and errors, and suitable moduli $q$, the algorithm recovers
the secret in time $n^{O(\log n)}$ as the ring degree $n$ grows. At the
standardized ML-KEM parameters, this algorithm is far more costly than
previously known attacks~\cite{cirgmodule}. Whether future attacks can
exploit the same structure at practical parameter sizes remains open.
This uncertainty motivates the study of public-key primitives whose
security can be related to problems on arbitrary lattices. 
Motivated by the role of modular arithmetic in this construction, we ask
whether a public key can be built from examples that reveal just one
prescribed bit of each product with a common secret multiplier.

Even learning the full modular product can be difficult for a neural network.
Lauter et al.\ trained transformers to predict $cx\bmod p$ for a fixed secret
$c$ and found that exact predictions on held-out inputs were rare~\cite{lauter}.
Power et al.\ observed a long delay between memorizing modular division
examples and predicting unseen entries, a phenomenon they called
\emph{grokking}~\cite{power}. Liu, Tegmark and coauthors linked this delay to
the formation of structured representations in modular addition~\cite{liu},
and Gromov showed that small networks could learn modular multiplication
tables~\cite{gromov}. Neural networks have also had partial success on
learning with errors (LWE), where the observations are noisy modular inner
products. SALSA recovered sparse binary secrets, and SALSA VERDE extended
recovery to sparse ternary and narrow Gaussian secrets~\cite{salsa,verde}.
Subsequent experiments improved recovery and reached denser
secrets~\cite{saxena,alfarano}, though these results concern combinations of
key size, modulus and secret sparsity outside the parameter sets used in
practice for ML-KEM~\cite{mlkem}.

For a single output bit, the gradient carries little information about the
multiplier. Takhanov et al.\ considered the supervised learning loss averaged over uniform
nonzero inputs $x$, each labeled by the prescribed bit of $cx\bmod p$, and
studied its gradient with respect to the trainable parameters~\cite{gradient}.
With the parameters held fixed and $c$ drawn uniformly from
$\mathbb F_p^\times$, they bounded the variance of this gradient by
$\tilde{O}\bigl((\log p)^2/\sqrt p\bigr)$ where $\tilde{O}$ hides a factor related to the regularity of the
model. When this norm is polynomially bounded in the bit
length of $p$, the variance is exponentially small, so most multipliers give
nearly the same gradient. This concentration is linked to an averaged form of
\emph{almost pairwise independence}~\cite{api,info}, a desirable property
of cryptographic function families~\cite{vaudenay}.

What can an algorithm recover if it has access to all the bits of a product?
At a known nonzero input $x$, the full product $y=cx\bmod p$ gives
$c=yx^{-1}$ in $\mathbb F_p$. In \emph{Learning from Modular Bits}, each
example reveals only one prescribed bit of the product. The bit is observed
exactly, without the additive error term of LWE. For an odd prime $p$ of bit length
$n=\lceil\log_2 p\rceil$, a \emph{bit-position rule} chooses
$i=i(n)\in\{1,\ldots,n\}$ in time polynomial in $n$. Let us number the binary
digits of the product from right to left, starting with $i=1$ at the
rightmost, least significant bit. We represent the observed bit by the sign
\[
 \phi_{c,i}(x)=(-1)^{[cx\bmod p]_i},\qquad c,x\in\mathbb{F}_p .
\]
Given $p$ and a list $S=((x_j,b_j))_{j=1}^m$ of field elements
and signs, $\mathsf{Learning}$-$\mathsf{from}$-$\mathsf{Modular}$-$\mathsf{Bits}_i$
asks whether some $c$ satisfies $\phi_{c,i}(x_j)=b_j$ for every $j$.
On a realizable list, $\mathsf{MultiplierRecovery}_i$ asks to find any such $c$.
Our first result, Theorem~\ref{thm:main}, establishes worst-case
$\mathsf{NP}$-hardness of deciding consistency under randomized polynomial-time
reductions for every bit-position rule. The proof is based on reduction of $\mathsf{DSDA}$,
a particular constant-gap promise problem in directed simultaneous
Diophantine approximation, to $\mathsf{Learning}$-$\mathsf{from}$-$\mathsf{Modular}$-$\mathsf{Bits}_i$. Its $\mathsf{NP}$-hardness follows from a theorem
of Eisenbrand and Rothvo\ss{}~\cite{er,thesis}.

Our second result is a public-key encryption scheme built from the least
significant bits of modular products. To encrypt a sign $t$, the sender
chooses a uniformly random subset $A\subseteq\{1,\ldots,m\}$ of the public
examples, as in Regev's
LWE-based scheme~\cite{regev}. The ciphertext consists of the sum
$u=\bigl(\sum_{j\in A}x_j\bigr)\bmod p$ and the masked sign
$t\prod_{j\in A}b_j$. We choose the public examples so that
$\phi_{c,1}(u)=\prod_{j\in A}b_j$ for every subset $A$. The receiver
therefore recovers $t$ by multiplying the received sign by $\phi_{c,1}(u)$.

Our security proof first uses a well-known reduction of the worst-case gap shortest vector problem
$\mathsf{GapSVP}_\gamma$ to scalar decision LWE~\cite{peikert,mp,blprs}.
We then show how to solve scalar decision LWE given an algorithm that,
on randomly generated keys, either recovers the private multiplier with
nonnegligible probability or predicts a freshly encrypted message bit
with nonnegligible advantage. For the least-significant-bit scheme,
Theorem~\ref{thm:lattice} gives this reduction for every sufficiently large
$n$-bit public prime, with lattice dimension $\ell=\lfloor\sqrt{n-1}\rfloor$
and approximation factor $\gamma(\ell)=\widetilde O(\ell^{11/2})$.
The reductions make only classical oracle queries. At the corresponding dimensions, a classical
polynomial-time predictor with this advantage yields a classical randomized
polynomial-time lattice algorithm, and a quantum polynomial-time predictor
yields a quantum polynomial-time lattice algorithm.

Let us now briefly outline an organization of the paper. Section~\ref{sec:half} reduces $\mathsf{DSDA}$ to modular half-interval
constraints, which Section~\ref{sec:bit} encodes by bit labels.
Sections~\ref{sec:pke} and~\ref{sec:lattice} give the least-significant-bit
scheme and its lattice reduction.

\paragraph{Notations.}
For $q\ge2$, $a\bmod q$ is the representative in $\{0,\ldots,q-1\}$,
and $H_q=\{1,\ldots,\frac{q-1}{2}\}$ for odd $q$. The superscript $\times$
denotes the group of invertible elements of a ring. In particular,
$\mathbb{F}_p^\times$ is the multiplicative group of
$\mathbb{F}_p=\mathbb{Z}/p\mathbb{Z}$. For $t\in\mathbb{Z}_{\ge0}$,
$[t]_i=\left\lfloor\frac{t}{2^{i-1}}\right\rfloor\bmod 2$, and for real $z$,
$\{z\}=z-\lfloor z\rfloor$. On a finite set $A$, $\operatorname{Unif}(A)$
denotes the uniform law and $d_{\mathrm{TV}}(P,Q)=\frac12\sum_{a\in A}|P(a)-Q(a)|$
the total variation distance. The logarithm $\log$ is natural, and $F\asymp H$
means that $F/H$ stays between positive constants.

\section{Worst-case hardness from DSDA}\label{sec:half}
Our first hardness result is given below.
\begin{theorem}[$\mathsf{NP}$-hardness of $\mathsf{Learning}$-$\mathsf{from}$-$\mathsf{Modular}$-$\mathsf{Bits}_i$]\label{thm:main}
For every bit-position rule $i(n)$, the problem $\mathsf{Learning}$-$\mathsf{from}$-$\mathsf{Modular}$-$\mathsf{Bits}_i$ belongs
to $\mathsf{NP}$ and is $\mathsf{NP}$-hard under Las Vegas polynomial-time many-one
reductions. The reduction always preserves the answer and runs in expected
polynomial time. A deterministic polynomial-time algorithm for this decision
problem would imply $\mathsf{NP}=\mathsf{RP}$. The same equality would
follow if a randomized polynomial-time algorithm for
$\mathsf{MultiplierRecovery}_i$ returned a consistent multiplier with
probability at least $\frac{2}{3}$ on every realizable instance.
\end{theorem}

The proof proceeds in two steps. We start from $\mathsf{DSDA}$, which asks
whether there is a common denominator $Q$ in a given range such that each
$Q\alpha_j$ approximates an integer from below. We choose an odd square
modulus $q$ and encode the bounds on $Q$ and its approximation errors as
conditions on a single residue $y$. Each prescribed multiple $a_jy\bmod q$
must lie in the lower half-interval $H_q=\{1,\ldots,\frac{q-1}{2}\}$.
Proposition~\ref{prop:half} gives the resulting deterministic reduction from
$\mathsf{DSDA}$ to $\mathsf{Half}$-$\mathsf{Intersection}$.

The second step reduces $\mathsf{Half}$-$\mathsf{Intersection}$ to
$\mathsf{Learning}$-$\mathsf{from}$-$\mathsf{Modular}$-$\mathsf{Bits}_i$.
In Section~\ref{sec:bit} we choose a prime $p$ suited to the prescribed bit
$i$ and translate each half-interval constraint into four labeled examples.
A solution modulo $q$ gives a multiplier satisfying all
the labels. Conversely, rounding a scaled version of any consistent multiplier
recovers a solution modulo $q$ (Proposition~\ref{prop:transfer}). Only the
construction of $p$ uses randomness.

Let $q\ge3$ be odd and let $a_1,\ldots,a_m\in(\mathbb Z/q\mathbb Z)^\times$.
Consider the evenness constraints $[a_jx\bmod q]_1=0$ for $1\le j\le m$.
When $q$ is prime, these constraints describe an instance of
$\mathsf{Learning}$-$\mathsf{from}$-$\mathsf{Modular}$-$\mathsf{Bits}_1$
in which every observed bit is zero. Since $x=0$ always satisfies the
constraints, we ask whether they admit a nonzero multiplier. Doubling permutes
$\mathbb Z/q\mathbb Z$ and maps $H_q=\{1,\ldots,\frac{q-1}{2}\}$ onto the
nonzero even residues $\{2,4,\ldots,q-1\}$. Thus the substitution
$x=2y\bmod q$ gives a bijection between the nonzero solutions of the
evenness constraints and the elements of
\begin{equation*}
 \left\{y\in\mathbb{Z}/q\mathbb{Z}\ \middle|\
   (a_jy)\bmod q\in H_q\ \text{for every }1\le j\le m\right\}
 =\bigcap_{j=1}^m a_j^{-1}H_q.
\end{equation*}
The problem $\mathsf{Half}$-$\mathsf{Intersection}$ asks whether this
intersection is nonempty.

We use the hardness theorem for directed Diophantine approximation due to
Eisenbrand and Rothvo\ss{}~\cite{er,erd}. In the formulation below, taken from
Rothvo\ss{}'s thesis~\cite[Theorem~7.10]{thesis}, the directed error is
$\lceil v_j\rceil-v_j=\{-v_j\}$ in each coordinate.

\begin{approximationtheorem}[Rothvo\ss{}, {\cite[Theorem~7.10, p.~86]{thesis}}]
There is a universal constant $c_2>0$ such that, for every fixed $c_1>0$,
the following problem, called the directed Diophantine approximation,
is $\mathsf{NP}$-hard: given rational numbers $\alpha_1,\ldots,\alpha_h$, a bound
$N\in\mathbb{N}$, and $0<\varepsilon\le 3\cdot 2^{-2h^{c_1}}$, the goal is
to distinguish the following cases:
\begin{align*}
 \text{\normalfont\textsc{yes}}\quad&
 \exists\,Q\in  \left[\left\lceil\frac{N}{2}\right\rceil,N\right]\cap\mathbb{N}:
 &\quad \max\limits_{1\le j\le h}\{-Q\alpha_j\}&\le\varepsilon,\\
 \text{\normalfont\textsc{no}}\quad&
 \forall\,Q\in \left[1,\lfloor h^{c_2/\log\log h}\rfloor N\right]\cap\mathbb{N}:
 &\quad \max\limits_{1\le j\le h}\{-Q\alpha_j\}&> 2^{h^{c_1}}\varepsilon.
\end{align*}
\end{approximationtheorem}

For our reduction it suffices to use constant gap factors in both the
bound on the denominator and the bound on the directed error. We denote
this weaker promise problem by $\mathsf{DSDA}$.

\begin{approximationtheorem}
An instance of $\mathsf{DSDA}$ is a tuple
$(\alpha_1,\ldots,\alpha_h,N,\varepsilon)$, where $h\ge1$, each $\alpha_j$ is rational, $N$ is a positive integer, and $\varepsilon$ is rational with
$0<\varepsilon<\frac{1}{16}$. The input is promised to satisfy one of the
following conditions:
\begin{align*}
 \text{\normalfont\textsc{yes}}\quad&
 \exists\,Q\in\left[\left\lceil\frac{N}{2}\right\rceil,N\right]\cap\mathbb{N},
 &\quad \max\limits_{1\le j\le h}\{-Q\alpha_j\}&\le\varepsilon,\\
 \text{\normalfont\textsc{no}}\quad&
 \forall\,Q\in[1,2N]\cap\mathbb{N},
 &\quad \max\limits_{1\le j\le h}\{-Q\alpha_j\}&>4\varepsilon.
\end{align*}
Deciding which condition holds is $\mathsf{NP}$-hard.
\end{approximationtheorem}
\begin{proof}
We reduce the promise problem of Theorem~7.10 of \cite{thesis} with $c_1=1$
to $\mathsf{DSDA}$. The corresponding gap factors are
\begin{equation*}
 \rho_\varepsilon=2^h,\qquad
 \rho_N=\left\lfloor h^{c_2/\log\log h}\right\rfloor.
\end{equation*}
We have
$h^{c_2/\log\log h}\to\infty$ as $h\to\infty$.
Hence there is a fixed integer $h_0\ge3$ such that for all $h\ge h_0$,
\begin{equation*}
 \rho_N\ge2,\qquad \rho_\varepsilon\ge4,\qquad
 0<\varepsilon\le \frac{3}{2^{2h}}<\frac{1}{16}.
\end{equation*}

If $h\ge h_0$, we return the source tuple unchanged. It satisfies the
input restrictions of $\mathsf{DSDA}$. The source \textsc{yes} condition
coincides with the \textsc{yes} condition
of $\mathsf{DSDA}$. If the source instance satisfies the \textsc{no} condition,
then for every $Q\in[1,2N]\cap\mathbb{N}$ we have $Q\le\rho_N N$, and thus
\begin{equation*}
 \max\limits_{1\le j\le h}\{-Q\alpha_j\}
 >\rho_\varepsilon\varepsilon\ge4\varepsilon.
\end{equation*}
Consequently the returned tuple satisfies the \textsc{no} condition of
$\mathsf{DSDA}$.

It remains to handle source instances with $h<h_0$. For these instances
we decide the source \textsc{yes} condition by testing the feasibility of
the following integer linear system in the variables $Q,z_1,\ldots,z_h$:
\begin{equation*}
 \left\lceil\frac{N}{2}\right\rceil\le Q\le N,\qquad
 0\le z_j-Q\alpha_j\le\varepsilon\quad(1\le j\le h),\qquad
 (Q,z_1,\ldots,z_h)\in\mathbb{Z}^{h+1}.
\end{equation*}
As the number of variables is bounded by the
constant $h_0$, Lenstra's algorithm \cite{lenstra} decides its feasibility
in deterministic polynomial time. 

The construction is therefore a deterministic polynomial-time many-one
reduction that maps promised source \textsc{yes} and \textsc{no} instances
into the corresponding cases of $\mathsf{DSDA}$. The claimed hardness
follows from Theorem~7.10 of \cite{thesis}.
\end{proof}
Let us now reduce $\mathsf{DSDA}$ to $\mathsf{Half}$-$\mathsf{Intersection}$ for certain $q$. The key ingredient on our proof is the following lemma.
\begin{lemma}\label{lem:dyadic}
For each integer $s\ge1$ and each $z\in\mathbb{Z}/q\mathbb{Z}$,
\begin{equation*}
(2^jz)\bmod q\in H_q\text{ for }0\le j<s 
 \quad\Longleftrightarrow\quad
 1\le z\bmod q\le\left\lfloor\frac{q-1}{2^s}\right\rfloor .
\end{equation*}
\end{lemma}
\begin{proof}
Let us denote $z\bmod q$ by $z_0$. Each element of $H_q$ has double at most $q-1$.
If the conditions on the left hold, induction on the parameter $j$ gives $(2^jz)\bmod q=2^j z_0$
for $0\le j<s$. The first condition gives $z_0\ge1$ and the last gives
$2^{s-1}z_0\le\frac{q-1}{2}$. Conversely, the asserted bound on $z_0$ implies that
 $z_0,2z_0,\ldots,2^{s-1}z_0$ are all in $H_q$.
\end{proof}

\begin{proposition}\label{prop:half} If $q$ is restricted to be the square of an odd integer,
the problem $\mathsf{Half}$-$\mathsf{Intersection}$ is $\mathsf{NP}$-hard.
\end{proposition}
\begin{proof}
Let us specify how we reduce an instance $(\alpha_1,\ldots,\alpha_h,N,\varepsilon)$
of $\mathsf{DSDA}$ to an instance of $\mathsf{Half}$-$\mathsf{Intersection}$
whose modulus is an odd square. For each $j$, let us set $\beta_j=\{\alpha_j\}$.
For every integer $Q$ we have $\{-Q\alpha_j\}=\{-Q\beta_j\}$, so a coordinate
with $\beta_j=0$ has zero directed error for every $Q$ and may be omitted. If all the
fractional parts vanish, $Q=N$ witnesses a \textsc{yes} instance of
$\mathsf{DSDA}$. In this case we return the modulus $q=9$ and the single
coefficient $a_1=1$, for which $y=1$ is a solution.

Otherwise let us reindex the remaining coordinates by $1\le j\le h$, redefining
$h$ as their number. For each $j$, the positive integers $A_j,B_j$ are
uniquely determined by the conditions
\begin{equation*}
 \beta_j=\frac{A_j}{B_j},\qquad 0<A_j<B_j,\qquad \gcd(A_j,B_j)=1 .
\end{equation*}
Our next goal is construct now a sufficiently large $q$ such that the consitions $Q\in\left[\left\lceil\frac{N}{2}\right\rceil,N\right]\cap\mathbb{Z}$, and
 $\{-Q\beta_j\}\le\varepsilon$, $1\le j\le h$ can be approximated by a set of solutions of an instance of $\mathsf{Half}$-$\mathsf{Intersection}$ modulo $q$. The main idea now is to use a sufficiently large modulus $q$ and model constraints $Q\leq 2N$ and 
$\{-Q\beta_j\}\leq 4\varepsilon$ via Lemma~\ref{lem:dyadic}.

Let us set $B=\max\limits_{1\le j\le h}B_j$ and
$D=\prod\limits_{j=1}^{h}A_jB_j$. We choose the least integer $v\ge1$ for which
\begin{equation*}
 q=(2^vD+1)^2>\frac{16(N+1)(B+1)}{\varepsilon}.
\end{equation*}
Successive doubling finds $v$ in polynomial time, and both $D$ and $q$ have polynomial
binary length. For each $j$ let us define $c_j=(q-1)\beta_j$. Since
$q\equiv1\pmod{A_jB_j}$, the number $c_j=A_j\frac{q-1}{B_j}$ is an integer, therefore $\beta_j = \frac{c_j}{q-1}$.
Moreover, $\gcd(A_j,q)=1$ and
$\frac{q-1}{B_j}$ divides $q-1$. It follows that $\gcd(c_j,q)=1$, that is $c_j\in (\mathbb{Z}/q\mathbb{Z})^\times$. Note that $Q\beta_j=\frac{Qc_j}{q}+\frac{Q\beta_j}{q}$

For a fixed coordinate $j$ and an integer $1\le Q\le2N$, let us set
$\delta=\frac{Q\beta_j}{q}$. Note that we chose $q$ large enough top satisfy
$0<\delta<\frac{1}{B_j}$. If $Q\beta_j$ is nonintegral, its fractional part is at
least $\frac{1}{B_j}$ so subtracting $\delta$ preserves
its ceiling. If $Q\beta_j$ is integral, the situation is the same. Hence $\lceil Q\beta_j-\delta\rceil=\lceil Q\beta_j\rceil$. Since
$\frac{Qc_j}{q}=Q\beta_j-\delta$, we obtain the identity
\begin{equation}
 \frac{(-c_jQ)\bmod q}{q}
   =\left\{-\frac{Qc_j}{q}\right\}
   =\{-Q\beta_j\}+\frac{Q\beta_j}{q}.
 \label{eq:directed}
\end{equation}
Let $y\in\mathbb{Z}/q\mathbb{Z}$ be a variable that we target to assign in a new instance of $\mathsf{Half}$-$\mathsf{Intersection}$. Its value corresponds to the denominator $Q$. To bound $Q$, let us define
\begin{equation*}
 s=\left\lfloor\log_2\!\left(\frac{q-1}{N}\right)\right\rfloor,
 \qquad T=\left\lfloor\frac{q-1}{2^s}\right\rfloor .
\end{equation*}
First, we introduce the following constraints to the instance of $\mathsf{Half}$-$\mathsf{Intersection}$:
\begin{align*}
 (2^\ell y)\bmod q &\in H_q &&(0\le\ell<s).
\end{align*}
All coefficients are invertible modulo $q$, since $q$ is odd.
By Lemma~\ref{lem:dyadic}, these conditions are equivalent to
$1\le Q\le T$, where $Q=y\bmod q$. By construction, $N\le T<2N$.

Let us choose the integer $k$ such that $2\varepsilon\le2^{-k}<4\varepsilon$ and set
$L=\left\lfloor\frac{q-1}{2^k}\right\rfloor$. 
Second, we introduce the following constraints to the instance of $\mathsf{Half}$-$\mathsf{Intersection}$:
\begin{align*}
 (-2^\ell c_jy)\bmod q &\in H_q &&(1\le j\le h,\quad 0\le\ell<k).
\end{align*}
By Lemma~\ref{lem:dyadic}, these conditions are equivalent to $1\le(-c_jQ)\bmod q\le L$ for every $j$, where $Q=y\bmod q$.
These two types of constraints define a new instance of $\mathsf{Half}$-$\mathsf{Intersection}$.

By the choice of $q$,
\begin{equation*}
 \varepsilon+\frac{N}{q}
 <2\varepsilon-\frac{2}{q}
 \le\frac{L}{q}<4\varepsilon .
\end{equation*}

For a \textsc{yes} witness $Q\le N$, identity~\eqref{eq:directed} puts each $\frac{(-c_jQ)\bmod q}{q}$ into $\bigl(0,\varepsilon+\frac{N}{q}\bigr]\subseteq \bigl(0,\frac{L}{q}\bigr]$, that is an instance of $\mathsf{Half}$-$\mathsf{Intersection}$ becomes satisfiable.
Conversely, a solution of $\mathsf{Half}$-$\mathsf{Intersection}$ gives the existence of such $Q$ that $1\le Q<2N$ and
$\{-Q\beta_j\}\le\frac{L}{q}<4\varepsilon$ for every $j$, excluding the
\textsc{no} case. 

It is straightforward to check that this reduction is polynomial-time in the size of input.
\end{proof}

\section{\texorpdfstring{Reduction of $\mathsf{Half}$-$\mathsf{Intersection}$ to $\mathsf{Learning}$-$\mathsf{from}$-$\mathsf{Modular}$-$\mathsf{Bits}_i$}{Reduction of Half-Intersection to Learning-from-Modular-Bits\_i}}\label{sec:bit}
\subsection{A gadget and a construction of a prime \texorpdfstring{$p$}{p}}
Given a prime $p$, let us introduce the following notations
\begin{equation}
K=\left\lceil\frac{p}{2^i}\right\rceil,\qquad
 d=K\cdot 2^i-p,\qquad \eta=\frac{d-1}{2^i}.
 \label{eq:parameters}
\end{equation}
We denote by $A_{p,i}$ the set of integers $0\le r<p$ whose bits at opposite residues satisfy
$([r]_i,[(-r)\bmod p]_i)=(0,1)$.

The $i$-th bit function $[r]_i$ has period $2^i$ on the nonnegative integers. $K$ is the number of such periods on $0,\ldots,p-1$.  By \eqref{eq:parameters}, $p=K\cdot 2^i-d$, so
the final $K$th period on $0,\ldots,p-1$ is shortened by $d$ entries. The following lemma shows that certain constraints  from  $\mathsf{Half}$-$\mathsf{Intersection}$ can be modeled by constraints from  $\mathsf{Learning}$-$\mathsf{from}$-$\mathsf{Modular}$-$\mathsf{Bits}_i$. This is the motivation behind introduction of $K$ and $d$.

\begin{lemma}\label{lem:bit}
If $1\le d\le 2^{i-1}$, then for every $0\le r<p$ we have
\begin{equation}
r\in A_{p,i}
 \quad\Longrightarrow\quad 0<\left\{\frac{Kr}{p}\right\}<\frac{1}{2}.
 \label{eq:sandwich1}
\end{equation}
Also, if $1\le d<2^{i-2}+1$, we have
\begin{equation}
 \eta<\left\{\frac{Kr}{p}\right\}<\frac{1}{2}-\eta
 \quad\Longrightarrow\quad r\in A_{p,i}. \label{eq:sandwich2}
\end{equation}
If $d=1$, all three conditions are equivalent.
\end{lemma}
\begin{proof}
All three conditions fail at $r=0$. For $r>0$, let us denote $r\bmod 2^i$ by $u$.
By construction, the condition $[r]_i=0$ is equivalent to
$0\le u<2^{i-1}$.

In that range,
$(p-r)\bmod 2^i=2^i-d-u$, so the condition $[-r]_i=1$ holds precisely when
\begin{equation}
 0\le u\le 2^{i-1}-d .
 \label{eq:gate}
\end{equation}
On the other hand, $K\cdot 2^i=p+d$ implies
\begin{equation*}
 \left\{\frac{Kr}{p}\right\}
   =\left\{\frac{u}{2^i}+\frac{dr}{2^ip}\right\}.
\end{equation*}
If \eqref{eq:gate} holds, the expression inside the braces on the right lies in
$\bigl(0,\frac{1}{2}\bigr)$, which proves \eqref{eq:sandwich1}. Otherwise $u\ge 2^{i-1}-d+1$ and this expression
lies in $\bigl(\frac{1}{2}-\eta,1+\eta\bigr)$. Its fractional part then lies outside
$\bigl(\eta,\frac{1}{2}-\eta\bigr)$. This proves \eqref{eq:sandwich2}.
\end{proof}

For $i=n$, we have $K=1$ and \eqref{eq:gate} gives
$A_{p,n}=\{1,\ldots,p-2^{n-1}\}$. For $i=1$ every odd prime has $d=1$,
so the two observations characterize the open half interval in \eqref{eq:sandwich1} and  \eqref{eq:sandwich2}
exactly.

\begin{lemma}[Construction of the prime]\label{lem:prime}
Given an odd $q\ge3$ and a bit-position rule $i(n)$, there is a Las Vegas algorithm with expected running time ${\rm poly}(\log q)$ that constructs
a prime $p>4q^2$ of bit length $n=\Theta(\log q)$ such that, for $i=i(n)$,
\begin{equation*}
 1\le d\le 2^{i-1},
 \qquad \eta<\frac{1}{8q}.
\end{equation*}
\end{lemma}
\begin{proof}
Let us set $k=\lceil\log_2(8q)\rceil$ and $n=C(k+1)+n_0$, where $C$ and $n_0$
are sufficiently large absolute integer constants. The $n$ binary positions
are numbered from $1$ on the right to $n$ on the left. We prescribe the bit
$1$ at positions $1$ and $n$
and at every position in
\begin{equation*}
 \max\{1,i-k+1\},\ \ldots,\ i,\qquad i=i(n).
\end{equation*}
Thus the highest $\min\{i,k\}$ of the lowest $i$ bits are all ones.

By Bourgain's theorem \cite{bourgain}, there is an absolute constant $c_0>0$ with
the following property. For sufficiently large $n$, fixing the least significant
digit to one and prescribing $b<c_0 n$ further digits gives asymptotically
$\frac{2^{n-b}}{\log(2^n)}$ primes below $2^n$, uniformly in those positions and
their prescribed values. Here $b\le k+1<c_0 n$. Among the $2^{n-1-b}$ admissible
candidates, the proportion of primes is therefore $\Omega\bigl(\frac{1}{n}\bigr)$.
At each trial, let us choose the free bits independently and uniformly and test
the resulting integer for primality by the algorithm of Agrawal, Kayal and Saxena
\cite{aks}. We return the first prime obtained in independent trials. The number of trials has expectation
$O(n)$. The leading digit ensures that $p\ge2^{n-1}>4q^2$.

If $i\le k$, then $p\bmod 2^i=2^i-1$ and $d=1$. If $i>k$, then
$2^i-2^{i-k}\le p\bmod 2^i<2^i$, whence $1\le d\le 2^i\cdot 2^{-k}$.
In either case $d\le 2^{i-1}$ and $\eta<\frac{1}{8q}$.
\end{proof}

\subsection{Reduction to four examples and recovery of a witness}\label{sec:transfer}

Let us specify how we reduce an instance $(q,a_1,\ldots,a_m)$ of
$\mathsf{Half}$-$\mathsf{Intersection}$ to an instance $(p,S)$ of
$\mathsf{Learning}$-$\mathsf{from}$-$\mathsf{Modular}$-$\mathsf{Bits}_i$ for the prescribed rule $i(n)$.
From $q$ we construct $p$ by Lemma~\ref{lem:prime} and evaluate $i(n)$
at $n=\lceil\log_2 p\rceil$. For each coefficient let us denote its
representative in $\{1,\ldots,q-1\}$ by $a$. In the order of the source
coefficients, we form $S$ by appending the four labeled examples
\begin{equation}
 (a,+1),\qquad (-a,-1),\qquad (a-q,+1),\qquad (q-a,-1),
 \label{eq:samples}
\end{equation}
where the first coordinates are regarded as elements of $\mathbb{F}_p$.
The resulting list has $4m$ entries. The four entries for a given $a$
impose $(ac)\bmod p\in A_{p,i}$ and $((a-q)c)\bmod p\in A_{p,i}$.
Note that $a\cdot \frac{y}{q} \equiv (a-q)\cdot \frac{y}{q} \bmod 1$. At other points the two constraints can differ.
For example, the source coefficients $1$ and $q-1$ admit no common witness,
but every sufficiently small $\theta>0$ satisfies
$\{\theta\},\{(q-1)\theta\}\in\bigl(0,\frac{1}{2}\bigr)$.
Testing both representatives permits the converse implication in the next proposition.
Let us also specify how we reduce the search for a solution of a solvable
$\mathsf{Half}$-$\mathsf{Intersection}$ instance to $\mathsf{MultiplierRecovery}_i$.
The target instance is the same pair $(p,S)$. Formula~\eqref{eq:decoder}
converts any consistent multiplier for $(p,S)$ into a solution of the source instance.

\begin{proposition}\label{prop:transfer}
The list of examples constructed by \eqref{eq:samples} is realizable if and only
if $(q,a_1,\ldots,a_m)$ has a solution. For every consistent multiplier $c$, a solution modulo $q$ is the
residue class of
\begin{equation}
 y=\left\lfloor\frac{q\,(Kc\bmod p)}{p}+\frac{1}{2}\right\rfloor .
 \label{eq:decoder}
\end{equation}
\end{proposition}
\begin{proof}
We assume that the coefficient list
is nonempty. If $1\le y<q$ represents a solution, let us denote by $z$ the
nearest integer to $\frac{py}{q}$ and set $c=K^{-1}z$ in $\mathbb{F}_p$. The inverse exists
since $1\le K<p$. For $t\in\{a,a-q\}$,
\begin{equation*}
 \left\{\frac{ty}{q}\right\}
 =\frac{ay\bmod q}{q}
 \in\left[\frac{1}{q},\,\frac{1}{2}-\frac{1}{2q}\right].
\end{equation*}
Replacing $\frac{y}{q}$ by $\frac{z}{p}$ changes $\frac{ty}{q}$ by at most
$\frac{q}{2p}<\frac{1}{8q}$. Since $\eta<\frac{1}{8q}$, it follows that
\begin{equation*}
 \eta<\left\{\frac{tz}{p}\right\}<\frac{1}{2}-\eta,
 \qquad
 \left\{\frac{tz}{p}\right\}
 =\left\{\frac{K\,(tc\bmod p)}{p}\right\}.
\end{equation*}
The implication in \eqref{eq:sandwich2} now proves consistency with all four
examples.

Conversely, for a consistent multiplier $c$, let us set $\theta=\frac{Kc\bmod p}{p}$.
For each $a$, the implication in \eqref{eq:sandwich1} gives
\begin{equation*}
 u=\{a\theta\}\in\left(0,\frac{1}{2}\right),\qquad
 v=\{(a-q)\theta\}\in\left(0,\frac{1}{2}\right).
\end{equation*}
The number $q\theta-(u-v)$ is an integer. Since $|u-v|<\frac{1}{2}$, it is the
unique nearest integer $y$ to $q\theta$, independent of $a$. Thus $y$ is precisely
the integer in \eqref{eq:decoder}. Substituting $q\theta=y+u-v$ gives
\begin{equation}
 \left\{\frac{ay}{q}\right\}
   =\left(1-\frac{a}{q}\right)u+\frac{a}{q}v
   \in\left(0,\frac{1}{2}\right).
 \label{eq:convex}
\end{equation}
Indeed, the right-hand side of \eqref{eq:convex} is congruent to $\frac{ay}{q}$ modulo one and is a
convex combination of $u$ and $v$. It follows that $ay\bmod q\in H_q$ for every
coefficient $a$. In particular the recovered residue class is nonzero.
\end{proof}

\begin{proof}[Proof of Theorem~\ref{thm:main}]
Let us specify the composite reduction from $\mathsf{DSDA}$ to
$\mathsf{Learning}$-$\mathsf{from}$-$\mathsf{Modular}$-$\mathsf{Bits}_i$. Given $(\alpha_1,\ldots,\alpha_h,N,\varepsilon)$,
we first construct the instance $(q,a_1,\ldots,a_m)$ of
$\mathsf{Half}$-$\mathsf{Intersection}$ in Proposition~\ref{prop:half}.
We then use Lemma~\ref{lem:prime} and \eqref{eq:samples} to construct the
target instance $(p,S)$. Proposition~\ref{prop:half} preserves the answer on the
two promised cases, and Proposition~\ref{prop:transfer} proves that $(p,S)$ is
realizable exactly when the intermediate instance has a solution.
Each half-interval constraint yields four labeled
examples, all at nonzero inputs because $0<a<q<p$. The arithmetic following the
prime construction is deterministic and takes polynomial time. An $n$-bit multiplier
certifies a \textsc{yes} instance of $\mathsf{Learning}$-$\mathsf{from}$-$\mathsf{Modular}$-$\mathsf{Bits}_i$. 

To see the consequence for decision, stop the Las Vegas reduction after six
times a polynomial upper bound on its expected running time and reject on
a timeout. By Markov's inequality the reduction finishes with probability
at least $\frac{5}{6}$. A deterministic polynomial-time decider for the
target problem would therefore decide $\mathsf{DSDA}$ with one-sided error.
Since $\mathsf{DSDA}$ is $\mathsf{NP}$-hard, this gives
$\mathsf{NP}\subseteq\mathsf{RP}$.

For the search assertion, use the same time limit for the reduction. On
completion, give $(p,S)$ to the hypothesized algorithm for
$\mathsf{MultiplierRecovery}_i$ and accept exactly when it returns a
multiplier satisfying every label in $S$. On a \textsc{no} input, every
possible reply fails this test. On a \textsc{yes} instance the conditional
probability of recovering a witness is at least $\frac{2}{3}$. The overall
acceptance probability is therefore at least $\frac{5}{9}>\frac{1}{2}$. This also gives
$\mathsf{NP}\subseteq\mathsf{RP}$. An accepting random tape is a polynomial-size
certificate, proving $\mathsf{RP}\subseteq\mathsf{NP}$.
\end{proof}

\section{Public-key encryption from the least significant bit}\label{sec:pke}
Let us now describe a public-key encryption scheme based on hardness of $\mathsf{Learning}$-$\mathsf{from}$-$\mathsf{Modular}$-$\mathsf{Bits}_1$.
The private key is $c$ and the public key consists of examples $(x_j,\phi_{c,1}(x_j))$ for which the
canonical residues $cx_j\bmod p$ sum to less than $p$. On such a list,
the label of a sum of selected inputs is the product of their labels.
The sender uses this product to mask a message bit. Random subset sums of
public samples also occur in Regev's LWE-based scheme \cite[Sec.~5]{regev}.

\begin{figure}[t]
\centering
\begin{tikzpicture}[pke]
  \node[pke panel] at (0,1.05) {(a)\enspace Key generation, encryption and decryption};
  \node[pke lane=pkeRecv] at (3.2,.45) {Receiver \textnormal{(keeps $c$)}};
  \node[pke lane=pkeSend] at (11.75,.45) {Sender \textnormal{(message $t$)}};

  \node[pke box=pkeRecv] (kg) at (3.2,0) {\rule{0pt}{2.6ex}%
    $c\pkesample\mathbb F_p^\times$\\[3pt]
    $r_1,\ldots,r_m\pkesample I_B=\{1,\ldots,B\}$\\[-1pt]
    {\footnotesize\color{black!60}\quad(resampled until some $r_j$ is odd)}\\[3pt]
    $x_j=c^{-1}r_j$ in $\mathbb F_p$\\[3pt]
    $b_j=(-1)^{[r_j]_1}=\phi_{c,1}(x_j)$\\[2pt]
    {\color{pkeRecv!40}\rule[2pt]{\linewidth}{.4pt}}\\
    $\mathsf{pk}=(p,S)$,\enspace $S=\bigl((x_j,b_j)\bigr)_{j=1}^{m}$};
  \node[pke tab=pkeRecv] at ($(kg.north west)+(8pt,0)$) {$\mathsf{KeyGen}(p)$};

  \node[pke box=pkeSend] (enc) at (11.75,0) {\rule{0pt}{2.6ex}%
    $t\in\{-1,+1\}$\\[3pt]
    $z\pkesample\{0,1\}^m$\\[3pt]
    $u=\bigl(\sum_{j=1}^{m}z_jx_j\bigr)\bmod p$\\[3pt]
    $\kappa=\prod_{j=1}^{m}b_j^{z_j}$\\[3pt]
    $v=t\kappa$};
  \node[pke tab=pkeSend] at ($(enc.north west)+(8pt,0)$) {$\mathsf{Enc}_{\mathsf{pk}}(t)$};

  \node[pke box=pkeRecv, below=9mm of kg.south, anchor=north] (dec) {\rule{0pt}{2.6ex}%
    $\mathsf{Dec}_c(u,v)=v\,\phi_{c,1}(u)=v\kappa=t$\\[1pt]
    {\footnotesize\color{black!60}\quad since $\phi_{c,1}(u)=\kappa$, see (b)}};
  \node[pke tab=pkeRecv] at ($(dec.north west)+(8pt,0)$) {$\mathsf{Dec}_c(u,v)$};

  \draw[pke msg] (kg.east |- enc.west) -- node[pke msglabel, above=1pt] {$\mathsf{pk}=(p,S)$} (enc.west);
  \draw[pke msg] (enc.south) |- node[pke msglabel, pos=.75, above=1pt] {$(u,v)$} (dec.east);
  \draw[pke secret] (kg.south) -- node[right=1pt, font=\footnotesize, text=pkeRecv] {secret $c$} (dec.north);

  \begin{scope}[yshift=-8.9cm]
    \node[pke panel] at (0,1.75) {(b)\enspace Why decryption is exact: the hidden residues add without wrapping around $p$};
    \def\B{1.25}
    \fill[pkeRecv!22] (.6,-.12) rectangle (.6+\B,.12);
    \foreach \a/\b/\c/\l in {0/.95/75/{r_{j_1}}, .95/2.15/55/{r_{j_2}},
                             2.15/2.8/75/{r_{j_3}}, 2.8/3.9/55/{r_{j_4}},
                             3.9/4.7/75/{r_{j_5}}}{
      \filldraw[pke seg=pkeRecv!\c] (.6+\a,.32) rectangle (.6+\b,.72);
      \node[font=\scriptsize, text=white] at (.6+\a/2+\b/2,.52) {$\l$};
    }
    \draw[pke brace] (.6,.74) -- node[above=4pt, font=\footnotesize] {$R=\sum_{j}z_jr_j$, \ each $r_j\le B$} (5.3,.74);
    \draw[densely dotted, line width=.6pt, draw=pkeRecv!60] (5.3,.32) rectangle (13.2,.72);
    \node[font=\footnotesize, text=pkeRecv!80] at (9.25,.52) {room for at most $m$ summands};
    \draw[pke axis, -{Stealth[length=2mm]}] (.6,0) -- (14.6,0);
    \foreach \x/\t in {.6/0, .6+\B/B, 13.2/mB, 14.15/p}
      \draw[pke tick] (\x,-.09) -- (\x,.09) node[pos=0, below=1pt, font=\footnotesize] {$\t$};
    \fill[pkeRecv] (5.3,0) circle (1.6pt);
    \draw[pkeRecv, line width=.6pt] (5.3,0) -- (5.3,.3);
    \node[font=\footnotesize, below=2pt, text=pkeRecv] at (5.3,-.02) {$R=cu\bmod p$};
    \draw[pke mbrace] (.6,-.48) -- node[below=5pt, font=\footnotesize] {$0\le R\le mB\le p-1$} (13.2,-.48);
    \node[pke note, anchor=north] at (7.6,-1.15)
      {so $cu\bmod p=R$ exactly, and\quad
       $\phi_{c,1}(u)=(-1)^{[R]_1}=\prod_{j}(-1)^{z_j[r_j]_1}=\prod_{j}b_j^{z_j}=\kappa$.};
  \end{scope}
\end{tikzpicture}
\caption{The public-key encryption scheme of Section~\ref{sec:pke}, with
$m=8n$ and $B=\lfloor (p-1)/m\rfloor$. (a)~The receiver publishes $m$
examples whose hidden residues $r_j=cx_j\bmod p$ are small; the sender masks
$t$ with the product of the labels of a random subset. (b)~Every subset sum
of residues stays below $p$, so the receiver reads the mask $\kappa$ from the
least significant bit of $cu\bmod p$.}
\label{fig:pke-lsb}
\end{figure}
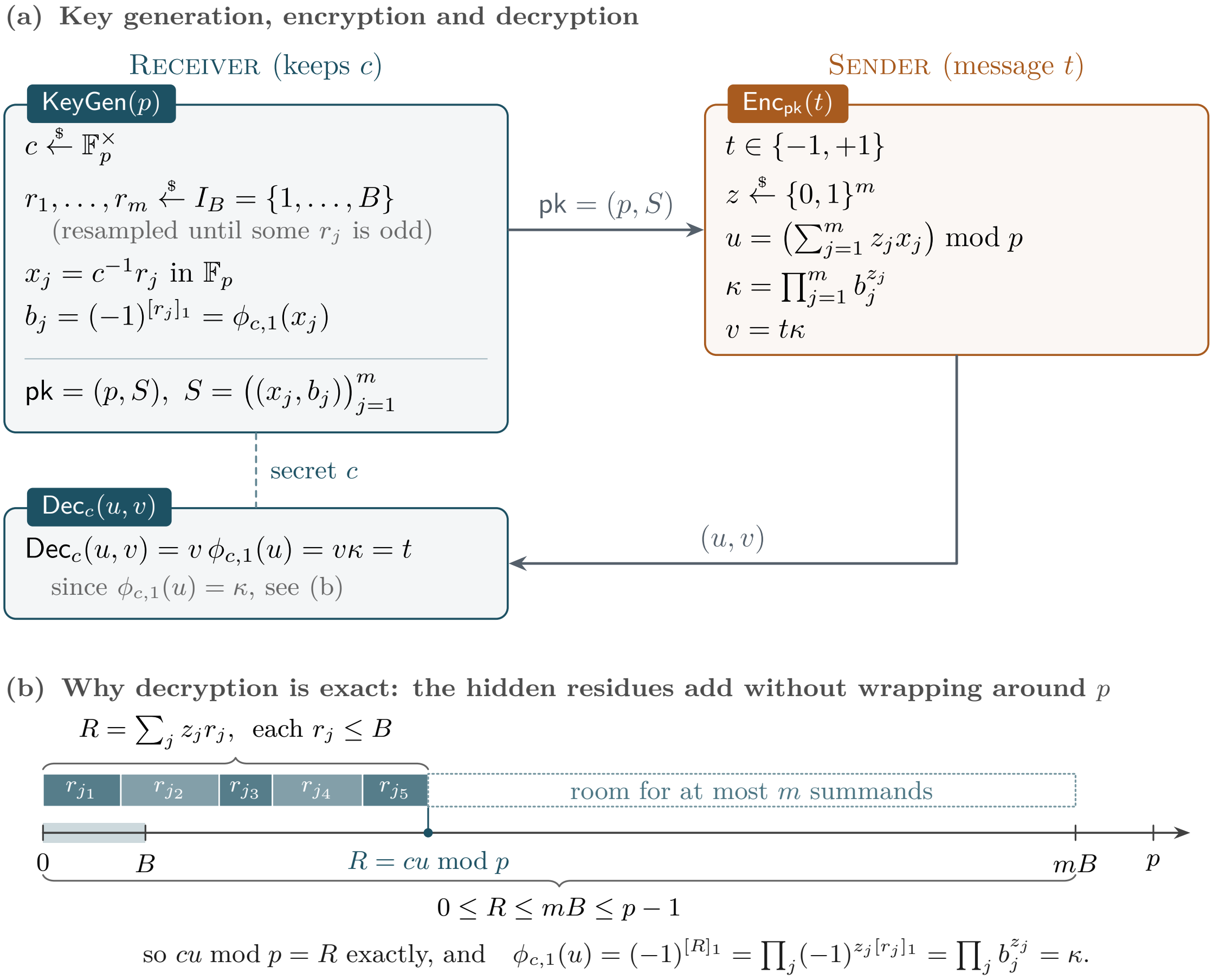

Fix an odd prime $p$ of bit length $n=\lceil\log_2 p\rceil$, and put
\begin{equation}
 m=8n,\qquad B=\left\lfloor\frac{p-1}{m}\right\rfloor,\qquad
 I_B=\{1,\ldots,B\}.
 \label{eq:pke-parameters}
\end{equation}
We assume $B\ge1$. We represent a message bit $a\in\{0,1\}$ by the sign
$(-1)^a$, in agreement with the definition of $\phi_{c,1}$.

\paragraph{Key generation.}
Choose $c$ uniformly from $\mathbb{F}_p^\times$. Independently draw $r_1,\ldots,r_m$ uniformly
from $I_B$, repeating the entire list of residues until at least one is odd.
The private key is $c$ and the public key is $\mathsf{pk}=(p,S)$, where
\begin{equation}
 S=((x_j,b_j))_{j=1}^m,\qquad
 x_j=c^{-1}r_j\ \text{in }\mathbb F_p,\qquad
 b_j=(-1)^{[r_j]_1}=\phi_{c,1}(x_j).
 \label{eq:pke-key}
\end{equation}
Write $(\mathsf{pk},c)\leftarrow\mathsf{KeyGen}(p)$ for this experiment.

\paragraph{Encryption and decryption.}
For a message $t\in\{-1,+1\}$, choose
$z=(z_1,\ldots,z_m)$ uniformly from $\{0,1\}^m$. The ciphertext
$\mathsf{Enc}_{\mathsf{pk}}(t)=(u,v)$ and the decryption rule are given by
\begin{gather}
 u=\left(\sum_{j=1}^m z_jx_j\right)\bmod p,\qquad
 \kappa=\prod_{j=1}^m b_j^{z_j},\qquad v=t\kappa, \label{eq:pke-enc}\\
 \mathsf{Dec}_c(u,v)=v\,\phi_{c,1}(u). \label{eq:pke-dec}
\end{gather}

\begin{proposition}[Perfect correctness]\label{prop:pke-correctness}
For every accepted key, every $t\in\{-1,+1\}$ and every choice of $z$,
$\mathsf{Dec}_c(\mathsf{Enc}_{\mathsf{pk}}(t))=t$.
\end{proposition}
\begin{proof}
We have $cu\equiv\sum_{j=1}^m z_jr_j$ modulo $p$. The integer on the right lies
between $0$ and $mB\le p-1$, so we have the equality $cu\bmod p=\sum_{j=1}^m z_jr_j $.
Consequently $\phi_{c,1}(u)=(-1)^{\sum_j z_jr_j}=\prod_j b_j^{z_j}=\kappa$.
Equation~\eqref{eq:pke-dec} gives $v\kappa=t$.
\end{proof}

In key recovery the algorithm $\mathcal A$ must return the sampled multiplier
$c$. In ciphertext indistinguishability the algorithm $\mathcal D$ is given
the public key and an encryption of an independent uniform sign $T$.
We denote
\begin{align}
 \varepsilon_{\mathrm{key}}
   &=\mathbb P\bigl[\mathcal A(\mathsf{pk})=c\bigr],\label{eq:pke-recovery}\\
 \varepsilon_{\mathrm{enc}}
   &=\left|\mathbb P\bigl[
       \mathcal D(\mathsf{pk},\mathsf{Enc}_{\mathsf{pk}}(T))=T\bigr]
                 -\tfrac12\right|.\label{eq:pke-ind}
\end{align}
The latter values are called the \emph{success probability} of $\mathcal A$ and the \emph{advantage}
of $\mathcal D$ respectively.
Both probabilities include key generation and the random choices of all
algorithms. The event in \eqref{eq:pke-recovery} specifies which multiplier
must be recovered even if $S$ admits several consistent multipliers.
The event in \eqref{eq:pke-ind} is a result of the
one-bit indistinguishability experiment under a chosen-plaintext attack
(IND-CPA) \cite{bdpr}. Note that for every accepted $S$, changing $z_j$ at any index with $b_j=-1$ reverses
$\kappa$. Hence $v$ alone is uniform for each fixed message. 

Fix a family of public odd primes $p_n$ of bit length $n$.
For each $n$, draw $(\mathsf{pk},c)\leftarrow\mathsf{KeyGen}(p_n)$
and, independently, draw $T$ uniformly from $\{-1,+1\}$.
If $p_n$ is drawn from a prescribed distribution on
$n$-bit primes, expectations in~\eqref{eq:pke-recovery} and~\eqref{eq:pke-ind} also include this draw.

We call the success probability of $\mathcal A$ or the advantage
of $\mathcal D$ \emph{nonnegligible} if the corresponding function
$\varepsilon(n)$ satisfies
\[
  \varepsilon(n)\ge n^{-k}
  \qquad\text{for some fixed }k>0
  \text{ and infinitely many }n.
\]

\paragraph{Remark (relation to learning with rounding).}
Costache and Smart~\cite{costachesmart} also encrypt with a random subset
of public pairs. Their scheme uses learning with rounding
(LWR)~\cite{bprlwr,akpwlwr,bgmrrlwr} over a polynomial ring. Bolboceanu
et al.~\cite{bolboceanulwr} generalize their ring construction.
Basso et al.~\cite{bassolwr} survey LWR-based schemes, including
Saber~\cite{saber}.
In the Costache--Smart scheme the secret is a polynomial $s$, and the
public inputs $a_j$ are uniform ring elements modulo $Q$. With rounding
modulus $q<Q$, the public labels $w_j$ and the ciphertext $(U,V)$ of
a bit $\mu$ are
\[
 \begin{aligned}
 w_j &= \left\lfloor \frac{q}{Q}(a_js\bmod Q)\right\rceil\bmod q,\\
 U &= \Bigl(\sum_{j\in A}a_j\Bigr)\bmod Q,\qquad
 V = \Bigl(\sum_{j\in A}w_j
           +\mu\Bigl\lfloor\frac{q}{2}\Bigr\rfloor\Bigr)\bmod q.
 \end{aligned}
\]
Here $\lfloor\cdot\rceil$ rounds each coefficient to the nearest integer,
and $A$ is a uniformly chosen subset of $\{1,\ldots,m\}$.

Subtracting $\tfrac{q}{Q}(Us\bmod Q)$ from $V$ leaves the encoded bit
plus the accumulated rounding error modulo $q$. Costache and Smart take
$q$ odd for binary messages. Decoding succeeds if each coefficient of
the total error has magnitude below $\tfrac12\lfloor q/2\rfloor$.
For even $q$, the vector scheme of Luo et al.~\cite{luolwr} has decoding
radius $q/4$. Each sample contributes at most $1/2$ in magnitude, so
$q>2m$ suffices for all subsets. This bound excludes $q=2$.
Nevertheless, formally setting $q=2$ for scalar labels gives
$V=\mu\oplus\bigoplus_{j\in A}w_j$, the masking rule in~\eqref{eq:pke-enc}
written in bits.

In fact, even the individual labels agree on our public examples. Take
$Q=p$, $a_j=x_j$ and $s=c$, and use $d=2^{-1}s\in\mathbb F_p$
as the scalar LWR secret.
Since $r_j=a_js\bmod p\le B<p/2$,
\[
 w_j=\left\lfloor\frac{2(a_jd\bmod p)}{p}\right\rceil\bmod 2
    =\left\lfloor [r_j]_1+\frac{r_j}{p}\right\rceil\bmod 2
    =[a_js\bmod p]_1 .
\]
Our decryption rule relies on a further property of the public key.
For every subset $A$, key generation ensures
$cu\bmod p=R=\sum_{j\in A}r_j\le mB<p$. Thus the residues add without
wrapping around $p$, and the receiver reads the mask
$\phi_{c,1}(u)=(-1)^R=\prod_{j\in A}b_j$ directly. This remains exact
for $p/2<R<p$, where binary nearest-integer rounding at $u$ would give
the opposite bit.

\section{A reduction from worst-case lattice problems}\label{sec:lattice}

For a lattice $L$, write $\lambda_1(L)$ for the Euclidean length of a
shortest nonzero vector. An instance of $\mathsf{GapSVP}_\gamma$ consists of
a basis of a rank-$\ell$ lattice $L$ and a rational threshold $t_0>0$.
The promise is that either $\lambda_1(L)\le t_0$ or
$\lambda_1(L)>\gamma(\ell)t_0$, and the task is to distinguish the two cases.
We use $\widetilde O$ to suppress factors polynomial in $\log\ell$.
A function of $n$ is negligible if its absolute value is eventually smaller
than $n^{-k}$ for every fixed $k>0$.

\begin{theorem}[Worst-case lattice hardness of the encryption scheme]\label{thm:lattice}
Let $p$ be a public odd prime of bit length $n$, use the parameters
of \eqref{eq:pke-parameters}, and set $\ell=\lfloor\sqrt{n-1}\rfloor$.
For some $\gamma(\ell)=\widetilde O(\ell^{11/2})$, there are classical
randomized polynomial-time oracle reductions from worst-case
$\mathsf{GapSVP}_\gamma$ in dimension $\ell$ to each of the following tasks.
\begin{enumerate}
 \item Recover the multiplier sampled by $\mathsf{KeyGen}(p)$ with
       nonnegligible success probability in \eqref{eq:pke-recovery}.
 \item Predict the encrypted message with nonnegligible advantage in
       \eqref{eq:pke-ind}.
\end{enumerate}
\end{theorem}

The bounds hold for each sufficiently large supplied prime $p$.
Since $n=\Theta(\ell^2)$, the same approximation factor is
$\widetilde O(n^{11/4})$ in the bit length of $p$.
An inverse-polynomial lower bound on the oracle's success probability or advantage
gives a polynomial-time solver at the corresponding lattice dimensions. 

\subsection{From LWE samples to samples of \texorpdfstring{$\mathsf{Learning}$-$\mathsf{from}$-$\mathsf{Modular}$-$\mathsf{Bits}_1$}{Learning-from-Modular-Bits\_1}}\label{sec:lwe-filter}
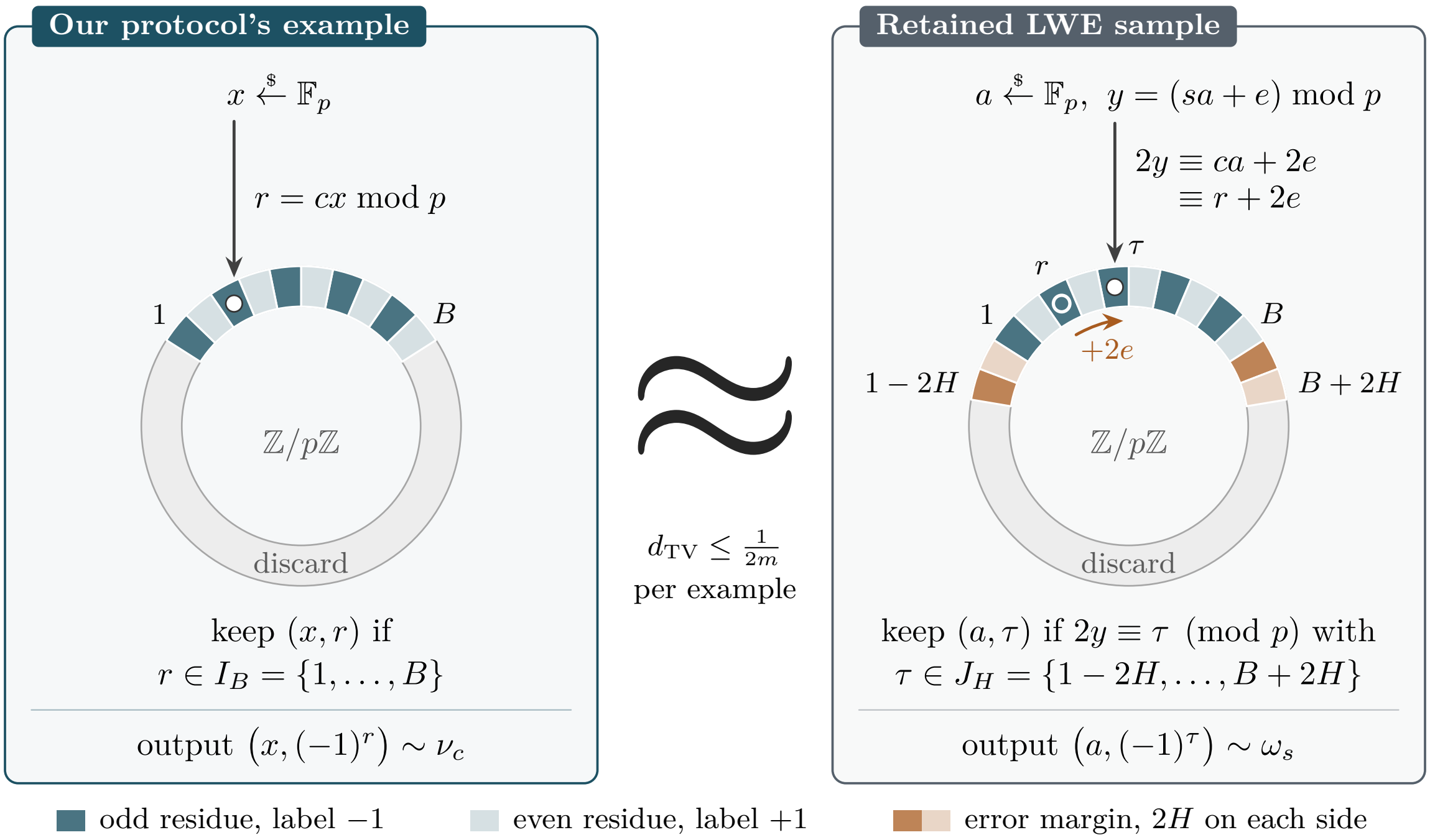
\begin{figure}[t]
\centering
\begin{tikzpicture}[pke]
  \def\ri{1.27}\def\ro{1.70}\def\rc{1.485}
  \def\cell#1#2{%
    \pgfmathsetmacro\cellfrom{147.5-11.5*(#1-1)}\pgfmathsetmacro\cellto{147.5-11.5*(#1)}%
    \filldraw[draw=white, line width=.6pt, fill=#2]
      (\cellfrom:\ro) arc[start angle=\cellfrom, end angle=\cellto, radius=\ro]
      -- (\cellto:\ri) arc[start angle=\cellto, end angle=\cellfrom, radius=\ri] -- cycle;}
  \def\ring{%
    \fill[black!7, even odd rule] (0,0) circle (\ro) (0,0) circle (\ri);
    \draw[black!35, line width=.5pt] (0,0) circle (\ro) (0,0) circle (\ri);
    \foreach \i in {1,3,5,7,9} {\cell{\i}{pkeRecv!80}}
    \foreach \i in {2,4,6,8,10} {\cell{\i}{pkeRecv!18}}
    \node[font=\footnotesize] at (141.75:1.92) {$1$};
    \node[font=\footnotesize] at (38.25:1.94) {$B$};
    \node[font=\footnotesize, text=black!65, inner sep=0pt] at (0,-1.45) {discard};
    \node[text=black!65] at (0,-.2) {$\mathbb Z/p\mathbb Z$};}

  \draw[pkeRecv, line width=.7pt, fill=pkeRecv!4, rounded corners=4pt] (0,0) rectangle (6.3,-8.05);
  \draw[pkePub, line width=.7pt, fill=pkePub!4, rounded corners=4pt] (8.8,0) rectangle (15.1,-8.05);
  \node[pke tab=pkeRecv] at (.28,0) {Our protocol's example};
  \node[pke tab=pkePub] at (9.08,0) {Retained LWE sample};

  \begin{scope}[shift={(3.15,-4.25)}]
    \ring
    \node[anchor=base west, inner xsep=0pt] at (-.80,3.42) {$x\pkesample\mathbb F_p$};
    \draw[pke msg, draw=black!75] (-.714,3.24) -- node[right=2pt, text=black] {$r=cx\bmod p$} (-.714,1.58);
    \filldraw[draw=black!80, fill=white, line width=.5pt] (118.75:\rc) circle (2.5pt);
    \node[align=center] at (0,-2.43) {keep $(x,r)$ if\\[1pt] $r\in I_B=\{1,\ldots,B\}$};
    \draw[pkeRecv!40, line width=.4pt] (-2.87,-3.02) -- (2.87,-3.02);
    \node at (0,-3.41) {output $\bigl(x,(-1)^{r}\bigr)\sim\nu_c$};
  \end{scope}

  \begin{scope}[shift={(11.95,-4.25)}]
    \ring
    \foreach \i in {-1,11} {\cell{\i}{pkeSend!75}}
    \foreach \i in {0,12} {\cell{\i}{pkeSend!25}}
    \node[font=\footnotesize, anchor=east] at (164.75:1.72) {$1-2H$};
    \node[font=\footnotesize, anchor=west] at (15.25:1.72) {$B+2H$};
    \node[anchor=base east, inner xsep=0pt] at (-.42,3.42) {$a\pkesample\mathbb F_p$,};
    \node[anchor=base west, inner xsep=0pt] at (-.24,3.42) {$y=(sa+e)\bmod p$};
    \draw[pke msg, draw=black!75] (-.148,3.22) -- node[right=2pt, pos=.42, text=black, align=left] {$2y\equiv ca+2e$\\[-1pt]$\phantom{2y}\equiv r+2e$} (-.148,1.73);
    \draw[white, line width=1pt] (118.75:\rc) circle (2.5pt);
    \node[font=\footnotesize] at (118.75:1.92) {$r$};
    \draw[->, pkeSend, line width=.9pt] (120:1.12) arc[start angle=120, end angle=93, radius=1.12];
    \node[font=\footnotesize, text=pkeSend] at (106:.83) {$+2e$};
    \filldraw[draw=black!80, fill=white, line width=.5pt] (95.75:\rc) circle (2.5pt);
    \node[font=\footnotesize] at (87.5:1.90) {$\tau$};
    \node[align=center] at (0,-2.43) {keep $(a,\tau)$ if $2y\equiv\tau\pmod p$ with\\[1pt] $\tau\in J_H=\{1-2H,\ldots,B+2H\}$};
    \draw[pkePub!40, line width=.4pt] (-2.87,-3.02) -- (2.87,-3.02);
    \node at (0,-3.41) {output $\bigl(a,(-1)^{\tau}\bigr)\sim\omega_s$};
  \end{scope}

  \node[text=black!85, inner sep=0pt] at (7.55,-4.1) {\scalebox{7}{$\approx$}};
  \node[font=\footnotesize, align=center] at (7.55,-5.75) {$d_{\mathrm{TV}}\le\frac{1}{2m}$\\[2pt]per example};

  \begin{scope}[yshift=-8.45cm, font=\footnotesize]
    \fill[pkeRecv!80] (.55,-.11) rectangle +(.3,.22);
    \node[anchor=west] at (.87,0) {odd residue, label $-1$};
    \fill[pkeRecv!18] (4.95,-.11) rectangle +(.3,.22);
    \node[anchor=west] at (5.27,0) {even residue, label $+1$};
    \fill[pkeSend!75] (9.45,-.11) rectangle +(.3,.22);
    \fill[pkeSend!25] (9.75,-.11) rectangle +(.3,.22);
    \node[anchor=west] at (10.07,0) {error margin, $2H$ on each side};
  \end{scope}
\end{tikzpicture}
\caption{A public example from our protocol before the acceptance test (left) and a
retained LWE sample (right). Both procedures draw a uniform element of
$\mathbb F_p$, test one residue, keep the draw if this residue falls in a short
window, and output its parity as the label. Left: the law that defines $\nu_c$ is written in the form
rejection. Conditional on $r\in I_B$, the residue $r$ is uniform on
$I_B$ and $x=c^{-1}r$, as in~\eqref{eq:pke-key}. Right: here $c=2s$, and the
filter sees $r=ca\bmod p$ only through $2y\equiv r+2e\pmod p$. The shift by $2e$
preserves parity, and the window is widened by $2H$ on each side to allow for
it. The bound on $d_{\mathrm{TV}}$ is for one example. For a list of $m$
examples we use $\omega_s^{\otimes m}\ge\frac12\nu_c^{\otimes m}$
(Lemma~\ref{lem:lwe-filter}). }
\label{fig:lwe-filter}
\end{figure}

Let us specify how we transform scalar learning-with-errors (LWE) samples
into a list of labeled pairs and compare its distribution with that of the
public examples in \eqref{eq:pke-key}. For a fixed private key
$c\in \mathbb{F}_p^\times$, key generation begins by drawing $r$
uniformly from $I_B=\{1,\ldots,B\}$. It assigns the label $(-1)^r$ to
$x=c^{-1}r$. Thus the label records the parity of the integer $r=cx\bmod p$.

Suppose that we observe a pair $(a,y)$ with $y\equiv sa+e\pmod p$, where
$s\ne0$ is the LWE secret and $e$ is an integer error. Let us take $c=2s$ in
$\mathbb F_p$ as the private key and denote by $r$ the integer $ca\bmod p$.
If we double the observed value $y$, we obtain
\[
  2y\equiv ca+2e\equiv r+2e\pmod p.
\]
The integer $r+2e$ has exactly the same parity as $r$, whatever the value of
$e$. The observation $2y$ determines this integer only up to a
multiple of $p$. Since $p$ is odd, adding or subtracting $p$ reverses parity.
For a public example of our protocol we know that $r\in I_B$. When the error is
small, this information allows us to identify the representative $r+2e$
from the observed value $y$.

Let us first consider the noiseless product $u=sa\bmod p$. The integer $2u$
is even, lies between $0$ and $2p-2$, and is congruent to $r$ modulo $p$.
It therefore equals $r$ when $r$ is even and $p+r$ when $r$ is odd.
Denoting the desired label by $b=(-1)^r$ and dividing by $2p$, we obtain
\begin{equation}
 \left\{\frac{sa}{p}\right\}=\frac{u}{p}
     =\frac{1-b}{4}+\frac{r}{2p}.
 \label{eq:pke-interval}
\end{equation}
For $r\in I_B$, the fractional part lies in $\bigl(0,\frac{B}{2p}\bigr]$
when $b=+1$ and in $\bigl(\frac12,\frac12+\frac{B}{2p}\bigr]$ when $b=-1$.
For both labels, the representative of $2u$ in $I_B$ is $r$. In the
presence of error, the corresponding integer is $r+2e$. A bound on $|e|$
tells us how far we must enlarge $I_B$ to include this integer.

In the structured LWE experiment, a single secret $s$ is drawn uniformly
from $\mathbb F_p$ and is used for all samples. Each sample has the form
\begin{equation}
 (a,y)\in\mathbb F_p^2,\qquad
 a\sim\operatorname{Unif}(\mathbb F_p),\qquad y=(sa+e)\bmod p.
 \label{eq:lwe-sample}
\end{equation}
Once $s$ and the error law are fixed, we generate the pairs independently,
each time drawing a uniform coefficient $a$ and an independent error $e$
from the specified law. In the uniform experiment, the pairs $(a,y)$ are independent
and uniform on $\mathbb F_p^2$. We apply the same rule to both experiments.
For the structured experiment, we assume that
\begin{equation}
 H=\left\lfloor\frac{B}{16m}\right\rfloor,\qquad
 \mathbb P(|e|>H)\le\frac{1}{4m}.
 \label{eq:lwe-tail}
\end{equation}
If $r\in I_B$ and $|e|\le H$, then $r+2e$ lies in the interval of integers
$J_H=\{1-2H,\ldots,B+2H\}$. As $J_H$ contains $B+4H<p$ consecutive
integers, at most one of them is congruent to $2y$ modulo $p$. We retain
$(a,y)$ precisely when such an integer $\tau$ exists and output
$(a,(-1)^\tau)$. This rule uses only $a$, $y$, and the public parameters.
Under the two conditions above, $\tau=r+2e$ and the reported label is
$(-1)^\tau=(-1)^r=\phi_{c,1}(a)$. For example, if $H\ge1$, $r=1$, and
$e=-1$, the representative in $J_H$ is $-1$, which gives the required
negative label. The canonical representative $p-1$ would give a positive
label.

The filter can also retain a list whose labels are inconsistent with every
multiplier. To see how this can happen even in the absence of noise, let us
suppose that $H\ge1$ and consider two samples with inputs $x=c^{-1}$ and
$-x$, both with error zero. The doubled observations are congruent to $1$
and $-1$ modulo $p$. Both integers belong to $J_H$, so the filter outputs
\[
 (x,-1),\qquad (-x,-1).
\]
For each $d\in \mathbb{F}_p^\times$, the two nonzero canonical residues $dx\bmod p$ and
$(-dx)\bmod p$ sum to $p$. Since $p$ is odd, one residue is even and the
other is odd. The multiplier $d=0$ assigns $+1$ to both inputs. Hence a
list containing these two pairs is a \textsc{no} instance of the
modular-bit decision problem. Let us now estimate the probability of an
event on which the entire retained list is drawn exactly as in key
generation before the test for a negative label.

\begin{lemma}\label{lem:lwe-filter}
Let $s\in \mathbb{F}_p^\times$, let $c=2s$ in $\mathbb F_p$, and suppose that the error law
satisfies \eqref{eq:lwe-tail}. By $\omega_s$ we denote the distribution of
a retained example in the structured experiment and by $\nu_c$ the distribution of one example in
\eqref{eq:pke-key} before the acceptance test on the list. For every
$(x,b)\in\mathbb F_p\times\{-1,+1\}$ and every list $S$ of $m$ examples,
\begin{equation}
 \omega_s(x,b)\ge\left(1-\frac{1}{2m}\right)\nu_c(x,b),\qquad
 \omega_s^{\otimes m}(S)\ge\frac12\,\nu_c^{\otimes m}(S).
 \label{eq:lwe-domination}
\end{equation}
\end{lemma}
\begin{proof}
Let us denote by $F$ the event that the sample is retained and by $E$ the
event that $r\in I_B$ and $|e|\le H$. We have seen that $E$ implies $F$.
Since $c\ne0$, multiplication by $c$ permutes $\mathbb F_p$. Hence
$r=ca\bmod p$ is uniform on $\{0,\ldots,p-1\}$ and independent of $e$.
Conditional on $E$, the residue $r$ is therefore uniform on $I_B$, and
the output is $(c^{-1}r,(-1)^r)$. This is exactly how a single public
example is generated.

It remains to determine how frequently $E$ occurs among the retained
samples. For every fixed error $e$, the map $a\mapsto 2sa+2e$ permutes
$\mathbb F_p$, so $\mathbb P(F)=(B+4H)/p$. Independence of $r$ and $e$
gives $\mathbb P(E)=(B/p)\mathbb P(|e|\le H)$. Consequently the conditional
probability $w=\mathbb P(E\mid F)$ satisfies
\[
 w=\frac{B}{B+4H}\,\mathbb P(|e|\le H)
   \ge\frac{1-\frac{1}{4m}}{1+\frac{1}{4m}}
   \ge 1-\frac{1}{2m},
\]
where we used $4H\le B/(4m)$ and \eqref{eq:lwe-tail}. The factor
$\mathbb P(|e|\le H)$ accounts for the error bound. The factor
$\frac{B}{B+4H}$ accounts for enlarging the interval from $I_B$ to $J_H$.
By conditioning on whether $E$ occurred, we obtain the decomposition
\[
 \omega_s=w\nu_c+(1-w)\rho_s .
\]
Here $\rho_s$ is a probability distribution. When $w<1$, it is the law
of a retained example for which $E$ fails. The probability of observing
$b\ne\phi_{c,1}(a)$ is zero under $\nu_c$, so under $\omega_s$ it is at
most $1-w\le\frac{1}{2m}$. For every
$(x,b)$ the first term contributes $w\nu_c(x,b)$, which proves the first
inequality in \eqref{eq:lwe-domination}. The decomposition also gives
$d_{\mathrm{TV}}(\omega_s,\nu_c)\le 1-w\le\frac{1}{2m}$.

For fixed $s$ and error law, successive retained examples are independent.
The probability that all $m$ of them satisfy $E$ is $w^m$. Conditional on
this event, their joint distribution is exactly $\nu_c^{\otimes m}$.
Bernoulli's inequality gives $w^m\ge(1-\frac{1}{2m})^m\ge\frac12$,
which proves the second inequality.
\end{proof}

To pass from these independent examples to a public key, let us recall
that $\mathsf{KeyGen}(p)$ accepts a list if at least one label is negative.
There are $\lfloor B/2\rfloor$ even residues in $I_B$, so the probability
of acceptance under $\nu_c^{\otimes m}$ is
$\eta_B=1-\bigl(\frac{\lfloor B/2\rfloor}{B}\bigr)^m$.
Let $P_c$ denote the distribution of the accepted public list for key $c$.
Acceptance is determined by the labels in $S$, so $P_c$ is
$\nu_c^{\otimes m}$ conditioned on the lists with a negative label. For such
a list $\nu_c^{\otimes m}(S)=\eta_B P_c(S)$, and $P_c(S)=0$ for every other
list. Since $\omega_s^{\otimes m}(S)\ge w^m\nu_c^{\otimes m}(S)$, every list
$S$ satisfies
\[
 \omega_s^{\otimes m}(S)\ge w^m\eta_B P_c(S)
                         \ge\frac{\eta_B}{2}\,P_c(S).
\]
In terms of events, with probability $w^m\eta_B$ all $m$ retained examples
satisfy $E$ and at least one label is negative. Conditional on this event,
the list has the law $P_c$. The label condition can be read off from the
list, whereas $E$ depends on the hidden residues and errors. The probability
of this event will suffice to bound the success of the tests in the next
subsection. 
The structured experiment has $s=0$ with probability $1/p$. Conditional on
$s\ne0$, the key $c=2s$ is uniform on $\mathbb{F}_p^\times$, as required by key generation.

We use the first $m$ pairs that the filter retains and examine at most
$N_{\mathrm{raw}}$ input pairs, where
\[
 N_{\mathrm{raw}}=\left\lceil\frac{4mp}{B+4H}\right\rceil=O(m^2).
\]
Each pair is retained with probability $(B+4H)/p$ both for a
fixed $s\ne0$ in the structured experiment and in the uniform experiment.
The number retained among $N_{\mathrm{raw}}$ independent trials is
therefore binomial with mean at least $4m$. A binomial tail bound shows
that the probability of a timeout, when fewer than $m$ pairs are retained,
is at most $e^{-\Omega(m)}$. In the uniform experiment, retention and the
label depend only on $y$. Hence the retained inputs $a$ remain independent
and uniform on $\mathbb F_p$, even conditional on their labels.

\subsection{Decision advantage from the two security experiments}\label{sec:lwe-advantage}
The \emph{advantage} of a test is the absolute difference between its
acceptance probabilities in the structured and in the uniform experiment,
that is, we are interested in
\[
 \mathrm{Adv}=\bigl|\mathbb P[\text{accept}\mid\text{structured}]
                   -\mathbb P[\text{accept}\mid\text{uniform}]\bigr|.
\]
To bound it from below, we bound the first probability from below and the
second from above.

\paragraph{Recovery of the sampled multiplier.} 
Let us specify how we use the recovery algorithm $\mathcal A$ to distinguish
the structured (i.e. LWE) and uniform experiments. On a timeout or a list with only
positive labels we reject. For every other list $S$, we give
$\mathsf{pk}=(p,S)$ to $\mathcal A$. We accept its reply $c'$ precisely when
$c'\in \mathbb{F}_p^\times$ and, for every $1\le j\le m$,
\[
 c'x_j\bmod p\in I_B,\qquad \phi_{c',1}(x_j)=b_j.
\]
If $S$ is inconsistent with every multiplier, every reply fails this test.
For a fixed $s\ne0$ in the structured experiment, the event of probability
$w^m\eta_B$ identified in the preceding subsection gives $\mathcal A$ a
list drawn from $P_c$. Whenever $\mathcal A$ recovers $c$ on this event,
its reply passes the test. Counting these successes alone gives a lower
bound on acceptance. Conditional on $s\ne0$, the multiplier
$c=2s$ is uniform on $\mathbb{F}_p^\times$. Averaging over $c$ and the coins of $\mathcal A$,
using $w^m\ge\frac12$ and accounting for timeouts, gives acceptance
probability at least
$(1-1/p)\eta_B\varepsilon_{\mathrm{key}}/2-e^{-\Omega(m)}$.

In the uniform experiment the two components of each pair $(a,y)$ are
independent, and the filter looks only at $y$. Thus the values of $y$ in the
$N_{\mathrm{raw}}$ input pairs determine which $m$ pairs are retained and
which labels they receive, or that a timeout occurs. Let us fix these values
and suppose that there is no timeout. The inputs $x_1,\ldots,x_m$ are then
the first components of $m$ fixed pairs, so they are independent and uniform
on $\mathbb F_p$. For a fixed $c'\in\mathbb F_p^\times$, each residue
$c'x_j\bmod p$ is uniform on $\{0,\ldots,p-1\}$, so all $m$ of them lie in
$I_B$ with probability $(B/p)^m$. The reply of $\mathcal A$ may depend on the
list, so we bound the probability that some $c'\in\mathbb F_p^\times$ passes
the test. By a union bound it is at most $(p-1)(B/p)^m$. On a timeout the
test rejects, so this also bounds the acceptance probability in the uniform
experiment. Subtracting it from the lower bound for the structured experiment
gives decision advantage at least
\begin{equation}
 \left(1-\frac1p\right)\frac{\eta_B}{2}\,\varepsilon_{\mathrm{key}}
 -(p-1)\left(\frac Bp\right)^m-e^{-\Omega(m)}.
 \label{eq:lwe-key-bound}
\end{equation}

\paragraph{Ciphertext indistinguishability.}
For any retained list $S$, let us set $\mathsf{pk}=(p,S)$. The encryption
formula \eqref{eq:pke-enc} uses only $S$, the message, and the sender's
random choices, so it defines a ciphertext even when $S$ is inconsistent.
For an independent uniform sign $T$, let us denote the predictor's bias
on this fixed list by $d(\mathsf{pk})$. Thus
\[
 d(\mathsf{pk})=
 \mathbb P\bigl[\mathcal D(\mathsf{pk},\mathsf{Enc}_{\mathsf{pk}}(T))=T
                    \mid\mathsf{pk}\bigr]-\tfrac12 ,
 \qquad \varepsilon_{\mathrm{enc}}
       =\bigl|\mathbb E_{\mathsf{KeyGen}(p)}d(\mathsf{pk})\bigr|.
\]
On lists outside the support of key generation, $\mathcal D$ may return
either sign. Its bias on such lists could cancel its bias on genuine keys
if we averaged signed biases over the filtered lists. To avoid this
cancellation we shall make two independent predictions on the same list.
Let us first bound $|d(\mathsf{pk})|$ on average in the uniform experiment.

Conditional on any retained label
vector $b$ with at least one negative entry, $X=(x_1,\ldots,x_m)$ is uniform
on $\mathbb F_p^m$. For each $h\in\{-1,+1\}$, exactly $2^{m-1}$ choices of
$z\in\{0,1\}^m$ have $\kappa=h$, and these choices are equiprobable given $h$.
For distinct $z,z'$, the probability over $X$ that
$\langle X,z\rangle=\langle X,z'\rangle$ in $\mathbb F_p$ is $1/p$, since
some coordinate of $z-z'$ equals $\pm1$. The leftover hash lemma applied on
each of the two sets \cite{ill,shoup} therefore gives
\begin{equation}
 d_{\mathrm{TV}}\bigl(\mathcal L(X,u,\kappa\mid b),
                       \mathcal L(X,U_p,U_{\pm}\mid b)\bigr)
 \le\frac12\sqrt{\frac{p}{2^{m-1}}}=:\delta_m,
 \label{eq:lwe-hash}
\end{equation}
where $\mathcal L$ denotes probability law, and $U_p$ and $U_{\pm}$ are
independent uniform elements of $\mathbb F_p$ and $\{-1,+1\}$, independent
of $X$ and $b$. Conditional on $X$ and $b$, replacing $(u,\kappa)$ by
$(U_p,U_{\pm})$ gives a guessing probability of $1/2$, because $T U_{\pm}$
is independent of $T$. Averaging the conditional total variation distances
over $X$ yields the left-hand side of \eqref{eq:lwe-hash}. Hence
$\mathbb E[|d(\mathsf{pk})|\mid b]\le\delta_m$ in the uniform experiment.

Let us now specify the test using the two predictions. On a timeout or a
list with only positive labels, we return a fair coin. For every other
list we encrypt two independent uniform messages with fresh randomness
and run $\mathcal D$ independently on the two ciphertexts. We accept when
both guesses are correct or both are incorrect. For fixed $\mathsf{pk}$ the
two correctness events are independent, each with probability
$\frac12+d(\mathsf{pk})$. Hence the conditional acceptance probability is
\begin{equation}
 \bigl(\tfrac12+d(\mathsf{pk})\bigr)^2+
 \bigl(\tfrac12-d(\mathsf{pk})\bigr)^2
 =\tfrac12+2d(\mathsf{pk})^2 .
 \label{eq:lwe-squared}
\end{equation}
The excess over $\frac12$ is now nonnegative on every list, including every
inconsistent list. In the structured experiment we may therefore count
only the contribution from lists distributed according to $P_c$.
By \eqref{eq:lwe-domination} the resulting lower bound on the excess is
$(1-1/p)\eta_B\mathbb E_{\mathsf{KeyGen}(p)}[d(\mathsf{pk})^2]-e^{-\Omega(m)}$.
The expectation is at least $\varepsilon_{\mathrm{enc}}^2$ by Jensen's
inequality. In the uniform experiment, $2d(\mathsf{pk})^2\le|d(\mathsf{pk})|$,
so \eqref{eq:lwe-hash} bounds the excess by $\delta_m$. The decision
advantage is at least
\begin{equation}
 \left(1-\frac1p\right)\eta_B\,\varepsilon_{\mathrm{enc}}^2
       -\delta_m-e^{-\Omega(m)}.
 \label{eq:lwe-enc-bound}
\end{equation}
Since $m=8n$, $p<2^n$ and $B/p\le 1/m$, both $\delta_m$ and
$(p-1)(B/p)^m$ are negligible in $n$.

\subsection{From a worst-case lattice to scalar LWE}\label{sec:lwe-parameters}

Given either oracle in Theorem~\ref{thm:lattice},
Section~\ref{sec:lwe-advantage} gives a test for distinguishing the scalar
samples in \eqref{eq:lwe-sample} from uniform pairs in $\mathbb F_p^2$.
The lower bound on its advantage requires the integer errors to satisfy
\eqref{eq:lwe-tail}. To complete the proof, we must obtain scalar
samples with this error bound from an LWE problem in dimension $\ell$
to which worst-case $\mathsf{GapSVP}_\gamma$ reduces.

The public modulus $p$ is an odd prime. The
auxiliary moduli $q=2^\ell$ and $Q_0=q^\ell$ are powers of two. In terms
of the dimension and the modulus, the two changes of parameters are
\[
 (\ell,q)\ \longrightarrow\ (1,Q_0)\ \longrightarrow\ (1,p).
\]
The first change encodes the $\ell$ coordinates of the secret in one
integer. The second carries this integer to the public modulus. To
bound the error introduced by each change, we need a bound on the
Euclidean norm of the secret before the change.

\paragraph{The LWE sample space.}
Let $d\ge1$ and $Q\ge2$ be integers. Write $\mathbb T=\mathbb R/\mathbb Z$
and let $\mathbb T_Q=Q^{-1}\mathbb Z/\mathbb Z$ be the subgroup of
$\mathbb T$ consisting of the $Q$ points $0,1/Q,\ldots,(Q-1)/Q$ modulo
one. The map $a\mapsto a/Q\bmod 1$ identifies the additive group
$\mathbb Z/Q\mathbb Z$ with $\mathbb T_Q$. We use this identification
in each coordinate of a vector.

For $\tau>0$, let $D_\tau$ denote the Gaussian law on $\mathbb R$ with
density $t\mapsto \tau^{-1}\exp(-\pi t^2/\tau^2)$. We call $\tau$ the
\emph{width} of the Gaussian. Its standard deviation is
$\tau/\sqrt{2\pi}$. For a fixed secret $\mathbf t\in\mathbb Z^d$, let
$A_{Q,\mathbf t,\tau}$ be the probability law of an ordered pair
$(\mathbf u,v)\in\mathbb T_Q^d\times\mathbb T$ defined as follows
\cite[Definition~2.11]{blprs}. Draw $\mathbf a$ uniformly from
$(\mathbb Z/Q\mathbb Z)^d$ and draw $E$ independently from $D_\tau$.
Set
\[
 \mathbf u=\frac{\mathbf a}{Q}\bmod\mathbb Z^d,\qquad
 v=\bigl(\langle\mathbf u,\mathbf t\rangle+E\bigr)\bmod 1 .
\]
The first component $\mathbf u$ is the vector of coefficients. The
second component $v$ is the scalar product with the secret, perturbed
by $E$ and reduced modulo one. Since $\mathbf t$ has integer coordinates,
the scalar product modulo one is independent of the representatives
chosen for $\mathbf u$. The law of the pair depends on $\mathbf t$
only through $\mathbf t\bmod Q$.

In the structured experiment, a secret is drawn once and, conditional
on this secret, the pairs are independent samples from
$A_{Q,\mathbf t,\tau}$. Unless another law is specified, the secret is
uniform modulo $Q$. In the uniform experiment, each $\mathbf u$ is
uniform on $\mathbb T_Q^d$ and each $v$ is uniform on $\mathbb T$,
with all draws independent. Uniform measure on $\mathbb T$ is Lebesgue
measure on $[0,1)$ under the identification modulo one.
\emph{Search LWE} asks for $\mathbf t\bmod Q$ given the structured
samples. \emph{Decision LWE} asks which experiment produced the list.
The advantage of a decision algorithm is defined as in
Section~\ref{sec:lwe-advantage}.

\begin{proof}[Proof of Theorem~\ref{thm:lattice}]
Recall that $n=\lceil\log_2p\rceil$, $m=8n$ and
$\ell=\lfloor\sqrt{n-1}\rfloor$. Thus $\ell^2+1\le n\le(\ell+1)^2$,
and our choice of moduli gives
\[
 Q_0=q^\ell=2^{\ell^2}\le 2^{n-1}<p .
\]
We work with sufficiently large $\ell$. Let $N=N_{\mathrm{raw}}$
denote the number of input pairs allowed by the filter in
Section~\ref{sec:lwe-filter}. Since $N=O(m^2)$ and $m=\Theta(\ell^2)$,
the number of pairs required is polynomial in $\ell$.

\paragraph{From lattice problems to decision LWE.}
The large-modulus form of Peikert's classical reduction
\cite[Theorem~3.1]{peikert}, stated in \cite[Theorem~2.16]{blprs},
has the following consequence. If $0<\alpha_0<1$,
$q\alpha_0\ge2\sqrt{\ell}$ and $q\ge2^{\ell/2}$, then an oracle for
search LWE in dimension $\ell$ at modulus $q$ and width $\alpha_0$
suffices to solve worst-case $\mathsf{GapSVP}_\gamma$ in dimension
$\ell$ for some $\gamma(\ell)=\widetilde O(\ell/\alpha_0)$.
We take
\[
 \alpha_0=\frac{1}{\ell^{9/2}(\log\ell)^4}.
\]
Because $q=2^\ell$, we have $q\alpha_0\ge2\sqrt{\ell}$ for all
sufficiently large $\ell$. Thus Peikert's reduction gives
$\gamma(\ell)=\widetilde O(\ell^{11/2})$. We verify below that this
choice also meets the error bound required by the scalar LWE filter.

At a power-of-two modulus, the search-to-decision reduction of
Micciancio and Peikert \cite[Theorem~3.1]{mp}, in the form of
\cite[Theorem~2.17]{blprs}, applies when $q^{-1}<\alpha_0$ and
$\alpha_0\sqrt{\log\ell}=o(1)$. It reduces search at width $\alpha_0$
to decision at a larger width $\alpha$, keeping the dimension and
modulus fixed. It suffices to choose $\alpha/\alpha_0$ growing faster
than $\log\ell$. Both hypotheses hold here, and we take
\[
 \alpha=\alpha_0(\log\ell)^2=\frac{1}{\ell^{9/2}(\log\ell)^2}.
\]
It therefore suffices to distinguish the two experiments just defined
at dimension $\ell$, modulus $q$ and width $\alpha$.

\paragraph{Replacing the uniform secret by a short integer vector.}
For a lattice or a translate of a lattice $S\subset\mathbb R^d$, write
$D_{S,\tau}$ for the discrete Gaussian that assigns to each
$\mathbf z\in S$ probability proportional to
$\exp(-\pi\|\mathbf z\|_2^2/\tau^2)$. For the normal-form reduction
and the two changes of parameters below, take the statistical error parameter
\[
 \xi=\exp\bigl(-(\log\ell)^2\bigr)=\ell^{-\log\ell}.
\]
This choice makes $N\xi$ negligible while keeping
$\log(2\ell(1+\xi^{-1}))=O((\log\ell)^2)$.
The normal-form reduction of Brakerski, Langlois, Peikert, Regev and
Stehl\'e \cite[Lemma~2.12]{blprs} applies, in particular, if
$q\ge25$ and $q\alpha\ge\sqrt{\log(2\ell(1+\xi^{-1}))}$.
Here the square root is $O(\log\ell)$ and
$q\alpha=2^\ell/(\ell^{9/2}(\log\ell)^2)$ grows exponentially in $\ell$.

The reduction uses $O(\ell+\log\log q)$ additional samples to replace
the uniform secret by a common integer vector
$\mathbf h=(h_1,\ldots,h_\ell)$ of law
$D_{\mathbb Z^\ell,\sqrt{2}\,q\alpha}$. The modulus and the error width
remain $q$ and $\alpha$. More precisely, a test with advantage
$\varepsilon$ for this secret law gives a test with advantage at least
$(\varepsilon-8\xi)/4$ for the uniform secret. The discrete Gaussian
norm bound in \cite[discussion preceding Corollary~3.3]{blprs} gives
\[
 R=2q\alpha\sqrt{\ell},\qquad
 \delta=\mathbb P\bigl(\|\mathbf h\|_2>R\bigr)\le 2^{-\ell}.
\]
We analyze both changes of parameters conditional on a fixed
$\mathbf h$ with $\|\mathbf h\|_2\le R$. The only information about
$\mathbf h$ required by the transformations is the public bound $R$.

\paragraph{The transformation of a sample.}
The dimension and modulus switching theorem of Brakerski et al.\
\cite[Theorem~3.1 and Lemma~3.5]{blprs} has the following form when
the output dimension is one. Let $d$ and $Q$ be the input dimension
and modulus, and let $Q'\ge2$ be the output modulus. Choose
$\mathbf g\in\mathbb Z^d$ to specify the output secret
$\langle\mathbf g,\mathbf t\rangle\bmod Q'$. Suppose that
$U>0$ bounds $\|\mathbf t\|_2$ and that a basis of the lattice
\[
 \Lambda=\mathbb Z^d+\frac{\mathbf g}{Q'}\,\mathbb Z
\]
is known. Let $b_\Lambda$ be the largest length of the Gram--Schmidt
vectors of this basis, and put
\[
 r=\max\{Q^{-1},b_\Lambda\}
       \sqrt{\frac{2}{\pi}\log\!\bigl(2d(1+\xi^{-1})\bigr)} .
\]
There is an efficient randomized map from $\mathbb T_Q^d\times\mathbb T$
to $\mathbb T_{Q'}\times\mathbb T$. On uniform input its output is
within $4\xi$ of uniform in total variation. On input of law
$A_{Q,\mathbf t,\tau}$ its output is within $10\xi$ of
$A_{Q',\langle\mathbf g,\mathbf t\rangle,\tau'}$, where
\[
 (\tau')^2=\tau^2+r^2\bigl(\|\mathbf t\|_2^2+U^2\bigr)
          \le \tau^2+2r^2U^2 .
\]
Here total variation on the sample space is the supremum of the
absolute difference of the two probabilities over measurable events.

For an input pair $(\mathbf u,v)$, the translate $\Lambda-\mathbf u$
is independent of the representative of $\mathbf u$ because
$\mathbb Z^d\subseteq\Lambda$. The map draws
$\mathbf f$ from $D_{\Lambda-\mathbf u,r}$ and chooses
$u'\in\mathbb T_{Q'}$ uniformly among the solutions of
$u'\mathbf g=\mathbf u+\mathbf f\bmod\mathbb Z^d$.
Such a solution exists by the definition of $\Lambda$. The map outputs
$(u',v+E'\bmod 1)$ with an independent $E'\sim D_{rU}$. Indeed,
\[
 u'\langle\mathbf g,\mathbf t\rangle
 \equiv \langle\mathbf u,\mathbf t\rangle
          +\langle\mathbf f,\mathbf t\rangle \pmod 1 .
\]
Thus the error relative to the new secret is
$E+E'-\langle\mathbf f,\mathbf t\rangle$ modulo one.
The cited result bounds the distance of the joint law of the two
output components from the LWE law above. The width $\tau'$ may depend
on the secret, but is the same for all samples with that secret.

\paragraph{Encoding the vector secret as an integer.}
Take $d=\ell$, $Q=q$, $Q'=Q_0$, $U=R$ and
$\mathbf g=(1,q,\ldots,q^{\ell-1})$. The new secret is represented by
\[
 s_0=\langle\mathbf g,\mathbf h\rangle=\sum_{j=1}^{\ell}q^{j-1}h_j .
\]
For this choice of $\mathbf g$, the basis used in
\cite[Corollary~3.4]{blprs} has $b_\Lambda=1/q$. Indeed, if
$\mathbf e_j$ is the $j$-th standard basis vector, set $\mathbf b_0=0$
and $\mathbf b_j=(\mathbf b_{j-1}+\mathbf e_j)/q$ for
$1\le j\le\ell$. Then $\mathbf b_\ell=\mathbf g/Q_0$ and
$q\mathbf b_j-\mathbf b_{j-1}=\mathbf e_j$. These identities show that
$\mathbf b_1,\ldots,\mathbf b_\ell$ generate $\Lambda$. Their
Gram--Schmidt vectors in this order are $\mathbf e_j/q$.

The Gaussian width in the approximating scalar LWE law at modulus
$Q_0$ is therefore at most $\beta_0$, where
\begin{equation}
 \beta_0^2=\alpha^2+\frac{4}{\pi}\log\!\bigl(2\ell(1+\xi^{-1})\bigr)
                   \left(\frac Rq\right)^2
           =O\!\left(\ell(\log\ell)^2\alpha^2\right).
 \label{eq:lwe-width-one}
\end{equation}
Here $R/q=2\alpha\sqrt{\ell}$, and the logarithmic factor is
$O((\log\ell)^2)$ by our choice of $\xi$.
For the next change of modulus we use the integer $s_0$ given by the
sum above. By Cauchy--Schwarz,
\begin{equation}
 |s_0|\le R\left(\sum_{j=0}^{\ell-1}q^{2j}\right)^{1/2}
       =R\left(\frac{Q_0^2-1}{q^2-1}\right)^{1/2}
       \le\frac{2Q_0 R}{q}=:R_1 .
 \label{eq:lwe-secret-norm}
\end{equation}

\paragraph{Passing to the public prime.}
Apply the same transformation with $d=1$, $Q=Q_0$, $Q'=p$,
$\mathbf g=(1)$ and $U=R_1$. The secret is now $s_0\bmod p$.
Since $\Lambda=p^{-1}\mathbb Z$ has basis $1/p$ and $Q_0<p$,
we have $\max\{Q_0^{-1},b_\Lambda\}=Q_0^{-1}$.
The resulting width is at most $\beta$, where
\begin{equation}
 \beta^2=\beta_0^2+\frac{4}{\pi}\log\!\bigl(2(1+\xi^{-1})\bigr)
                      \left(\frac{R_1}{Q_0}\right)^2
         =O\!\left(\ell(\log\ell)^2\alpha^2\right).
 \label{eq:lwe-width-final}
\end{equation}
Indeed, $R_1/Q_0=2R/q$ by \eqref{eq:lwe-secret-norm}, and
$\log(2(1+\xi^{-1}))=O((\log\ell)^2)$. Substituting the decision
width $\alpha$ gives the bound on the final scalar width
\[
 \beta=O\!\left(\sqrt{\ell}\,\log\ell\,\alpha\right)
      =O\!\left(\frac{1}{\ell^4\log\ell}\right).
\]

\paragraph{A uniform secret and integer observations.}
For the fixed vector $\mathbf h$, the ideal structured law after the
two transformations consists of independent pairs
$(a/p,v)\in\mathbb T_p\times\mathbb T$ with
\[
 a\sim\operatorname{Unif}(\mathbb F_p),\qquad
 v=(as_0/p+E)\bmod 1,\qquad E\sim D_\tau ,
\]
where $a$ and $E$ are independent and $\alpha\le\tau\le\beta$.
Draw a single $w$ uniformly from $\mathbb F_p$, independently of the
entire list, and add $wa/p$ modulo one to each observation $v$.
The common secret becomes $s=(s_0+w)\bmod p$. Even conditional on
$\mathbf h$ and $\tau$, the new secret is uniform on $\mathbb F_p$.

For $v'\in\mathbb T$, let
$\operatorname{rnd}_p(v')=\lfloor p\widetilde v'+1/2\rfloor\bmod p$,
where $\widetilde v'$ is any real representative of $v'$. Changing
this representative by an integer changes the rounded integer by a
multiple of $p$. For each shifted observation the output pair $(a,y)$
therefore satisfies
\[
 y=\operatorname{rnd}_p(v+wa/p)=(as+e)\bmod p,\qquad
 e=\lfloor pE+1/2\rfloor .
\]
This is \eqref{eq:lwe-sample}, with independent errors conditional on
the common width and secret. In the ideal uniform experiment, for any
fixed $w$ and $a$, translation by $wa/p$ preserves uniform measure on
$\mathbb T$. Each of the $p$ rounding intervals has length $1/p$.
Consequently the output pairs are independent and uniform on
$\mathbb F_p^2$ even conditional on $w$.

\paragraph{The integer error bound.}
By \eqref{eq:pke-parameters} and \eqref{eq:lwe-tail},
$B=\lfloor(p-1)/m\rfloor$ and $H=\lfloor B/(16m)\rfloor$.
Since $p>2^{n-1}$ and $m=8n=\Theta(\ell^2)$, we have
$H/p\sim 1/(16m^2)=\Theta(\ell^{-4})$. Since
$\beta=O(1/(\ell^4\log\ell))$, there is an absolute constant $a>0$
such that every width $\tau\le\beta$ arising in the reduction satisfies
\[
 \frac{H+1/2}{p\tau}\ge\frac{H}{p\beta}\ge a\log\ell .
\]
The event $|e|>H$ requires $|E|\ge(H+1/2)/p$. The Gaussian tail bound
therefore gives, for all sufficiently large $\ell$,
\[
 \mathbb P(|e|>H\mid\tau)
 \le 2\exp\!\left(-\pi\left(\frac{H+1/2}{p\tau}\right)^2\right)
 \le 2\exp\!\bigl(-\pi a^2(\log\ell)^2\bigr)
 \le\frac{1}{4m}.
\]
Thus \eqref{eq:lwe-tail} holds for every width arising from a vector
of norm at most $R$.

The final rounding can be performed with $2n+\ell$ fractional bits.
An approximation with error at most $2^{-(2n+\ell)}$ can change the
rounded value only within that distance of one of the $p$ interval
boundaries. The density of a Gaussian of width $\tau$ modulo one is
$O(1+\tau^{-1})$, uniformly under translation, and $\tau\ge\alpha$.
In the uniform experiment the density is one. Over $N$ observations
the resulting change in either acceptance probability is at most
$O\bigl(Np\,2^{-(2n+\ell)}(1+\alpha^{-1})\bigr)$, negligible in $\ell$.

\paragraph{Composition of the reductions.}
For either test of Section~\ref{sec:lwe-advantage}, let $\Delta$ be the
corresponding lower bound in \eqref{eq:lwe-key-bound} or
\eqref{eq:lwe-enc-bound}. In both tests the structured acceptance
probability exceeds the uniform acceptance probability by at least
$\Delta$ under the ideal laws. The bound holds for every admissible
width because the shifted secret is uniform conditional on that width.
It therefore also holds after averaging over $\mathbf h$ conditional
on $\|\mathbf h\|_2\le R$.

For each change of parameters, applying the sample map independently
to $N$ pairs incurs total variation error at most $10N\xi$ on
structured input and $4N\xi$ on uniform input. Further randomized
processing cannot increase these distances. The two changes together
thus cost at most $28N\xi$ in the acceptance probability difference.
Since $N=O(m^2)=O(\ell^4)$, this loss is
$O(\ell^4\exp(-(\log\ell)^2))$, which is negligible in $\ell$.
Removing the condition on $\|\mathbf h\|_2$ costs at most
$\delta\le2^{-\ell}$. Including the rounding error
and applying the normal-form reduction gives advantage at least
$\Delta/4$ up to a negligible additive loss for decision LWE in
dimension $\ell$ at modulus $q$ and width $\alpha$.

Since $n=\Theta(\ell^2)$, an inverse-polynomial success probability
in \eqref{eq:pke-recovery} or advantage in \eqref{eq:pke-ind} gives
an inverse-polynomial lower bound on $\Delta$ in terms of $\ell$.
If $p$ is random at a fixed bit length $n$, the reduction can draw
$p$ by the same rule as key generation. The bounds on the signed
difference of acceptance probabilities then average over $p$. For
message prediction, the mean squared bias over $p$ is at least the
square of the mean bias. The search-to-decision and classical lattice
reductions then solve worst-case $\mathsf{GapSVP}_\gamma$ with
$\gamma(\ell)=\widetilde O(\ell/\alpha_0)=\widetilde O(\ell^{11/2})$.
\end{proof}

The oracle queries consist of classical public keys and ciphertexts.
The two predictions in \eqref{eq:lwe-squared} use independent
executions of the predictor. Hence a quantum polynomial-time predictor
with nonnegligible advantage on these classical inputs would yield a
quantum polynomial-time algorithm for the same worst-case lattice
problem. Quantum hardness of $\mathsf{GapSVP}_\gamma$ at these
parameters therefore implies one-bit IND-CPA security in this model.

\section{A remark on derandomization}\label{sec:discussion}
For every bit-position rule, a deterministic polynomial-time algorithm producing a
prime as in Lemma~\ref{lem:prime} would make the reduction from
$\mathsf{Half}$-$\mathsf{Intersection}$ to $\mathsf{Learning}$-$\mathsf{from}$-$\mathsf{Modular}$-$\mathsf{Bits}_i$ deterministic.
Finding a single such prime suffices. For $i=1$, every odd prime $p>4q^2$
of polynomial binary length is suitable, since $d=1$. Thus a deterministic
polynomial-time algorithm for constructing large primes would suffice for the
least significant bit. Under the Riemann hypothesis (which we now know to be true), the classical
general bound gives a prime above $X$ within an interval of length
$O(\sqrt{X}\log X)$ \cite{polymath,cms}. At $X\asymp2^n$ this still permits a search
of exponential length. Whether the generalized Riemann hypothesis alone suffices for
deterministic polynomial-time construction of large primes at every requested length
remains open \cite{tao,polymath,clors}.

\section*{AI Disclosure}
\addcontentsline{toc}{section}{AI Disclosure}
Generative AI was used to assist with technical parts of mathematical proofs, drafting, and LaTeX preparation.
\clearpage
\phantomsection

\end{document}